\documentclass[aps,prd,twocolumn,superscriptaddress,nofootinbib,longbibliography,amsmath,amssymb]{revtex4-2}

\usepackage{amsfonts}
\usepackage{bm}
\usepackage{graphicx}
\usepackage{float}
\usepackage{booktabs}
\usepackage{xcolor}

\usepackage[colorlinks=true,
            citecolor=blue,
            urlcolor=blue,
            linkcolor=red]{hyperref}

\usepackage{orcidlink}

\allowdisplaybreaks

\begin{document}


\title{Vegh--dRGT massive gravity: stellar structure framework and an exact isotropic interior solution}

\author{Sudan Hansraj\orcidlink{0000-0002-8305-7015}}
\email[]{hansrajs@ukzn.ac.za }
\affiliation{Astrophysics Research Centre, School of Mathematics,
Statistics and Computer Science, University of KwaZulu-Natal,
Private Bag X54001, Durban 4000, South Africa}

\author{Abdelghani Errehymy\orcidlink{0000-0002-0253-3578}}
\email[ ]{abdelghani.errehymy@gmail.com (Corresponding author)}
\affiliation{Astrophysics Research Centre, School of Mathematics,
Statistics and Computer Science, University of KwaZulu-Natal,
Private Bag X54001, Durban 4000, South Africa}
\affiliation{Jadara Research Center, Jadara University, Irbid 21110, Jordan}
\affiliation{Center for Theoretical Physics, Khazar University, 41 Mehseti Str., Baku, AZ1096, Azerbaijan}

\date{\today}

\begin{abstract}
We develop a framework for static, spherically symmetric stellar configurations in de Rham–Gabadadze–Tolley (dRGT) massive gravity with the spatially degenerate Vegh reference metric. Starting from the action, we derive the anisotropic-fluid field equations, pressure-isotropy condition, and modified Tolman–Oppenheimer–Volkoff (TOV) equation. A Birkhoff-type theorem establishes a unique Schwarzschild-type vacuum exterior with constant and linear radial corrections. We obtain a new exact isotropic interior solution in closed form through quadratures. Remarkably, its GR limit violates the dominant energy condition near the centre, whereas a nonzero graviton mass removes this pathology, yielding the consistency constraint $c_1C\leq0$. Darmois–Israel matching connects a physically admissible shell to a regular core. Density, pressure, sound speed, adiabatic index, energy conditions, active gravitational mass, and compactness satisfy viability criteria within $-0.8\lesssim\beta\lesssim-0.4$. The total mass is exactly $M_\star=4\pi c_8/(3\kappa\sqrt K)$, independently of the graviton coupling. Three polytropic EOSs reveal an EOS-independent anticorrelated mass–radius shift: for $\gamma_1=m^2c_1C=-0.02\,\mathrm{km}^{-1}$, $M_{\max}$ decreases by $5$–$8\%$, while $R_{1.4}$ increases by $7$–$10\%$. Combining $M_{\max}\geq2\,M_\odot$ with GW170817 tidal-radius constraints yields $-4\times10^{-2}\,\mathrm{km}^{-1}\lesssim m^2c_1C\leq0$, providing a complementary compact-star probe of graviton mass.
\end{abstract}
\maketitle


\section{Introduction}
\label{sec:intro}

Einstein's general relativity (GR) has passed an impressive array of solar-system and gravitational-wave tests \cite{will,abbott2017}, yet it is widely viewed as incomplete at both ultraviolet and infrared extremes. At high energies, GR is perturbatively non-renormalisable and lacks a consistent quantum description \cite{donoghue}. In the infrared, the observed late-time accelerated expansion of the universe \cite{perlmutter,riess} forces the introduction of dark energy—a component with no fundamental microscopic origin. An alternative paradigm is to modify the gravitational sector directly. Among the many proposals, \emph{massive gravity} occupies a theoretically rich position: giving the graviton a small mass \(m\) alters the long-range behaviour of gravity and may explain cosmic acceleration without dark energy \cite{hinterbichler}. The first Lorentz-invariant linear theory was given by Fierz and Pauli~\cite{fierz}, but was found to suffer from the van~Dam--Veltman--Zakharov (vDVZ) discontinuity~\cite{vdvz}, partially screened by the Vainshtein mechanism~\cite{vain}. At the nonlinear level, generic massive gravity theories contain the Boulware--Deser ghost~\cite{bd}. Moreover, the graviton mass introduces an additional scale that can ameliorate the cosmological constant problem \cite{deRhamreview}.

The modern ghost-free formulation of massive gravity was achieved by de Rham, Gabadadze and Tolley (dRGT) \cite{drgt}, building on the St\"{u}ckelberg restoration of gauge invariance~\cite{stuckl} and the proof of ghost freedom by Hassan and Rosen~\cite{hassan1,hassan2}. Their construction employs a fixed reference (fiducial) metric \(f_{ab}\) to build interaction potentials that eliminate the Boulware–Deser ghost~\cite{bd}. Despite its theoretical elegance, the dRGT framework faces a practical challenge: for most choices of \(f_{ab}\), the resulting field equations are prohibitively complicated for realistic stellar modelling. A powerful simplification was introduced by Vegh \cite{vegh}, who chose a \emph{spatially degenerate} reference metric with support only on the angular coordinates,
\[
f_{ab}=\mathrm{diag}(0,0,C^2 r^2, C^2 r^2\sin^2\theta).
\]
This metric is non-invertible, breaks Lorentz invariance explicitly, but yields tractable equations and remains free of ghost instabilities \cite{cai,vegh}. The Vegh reference metric has been successfully applied to black hole thermodynamics \cite{cai} and anisotropic neutron stars \cite{hendi,li}, but a systematic derivation of stellar structure equations and exact interior solutions in this sector is still lacking.

From an observational perspective, the graviton mass is tightly constrained by gravitational wave propagation. The GW170817 event placed the bound \(m_g \lesssim 10^{-22}\,\text{eV}\) \cite{abbott2017massive}, but such limits come from the weak-field regime. Neutron stars—the densest observable objects in the universe—offer a complementary probe: modifications to hydrostatic equilibrium and the maximum mass can be used to constrain \(m_g\) at nuclear densities \cite{katsuragawa}. Thus, developing a complete framework for relativistic stars in Vegh–dRGT gravity is not only a theoretical exercise but also a prerequisite for future multimessenger constraints.

The present article introduces three main advances. Firstly, we derive, from first principles, the field equations for anisotropic matter in Vegh--dRGT massive gravity, the pressure-isotropy condition, and the modified TOV equation, in forms suitable for both analytic study and future numerical integration.
Next we show that the spherically symmetric vacuum exterior is necessarily static and of Schwarzschild type, modified by the massive-gravity sector, and we obtain a new closed-form exact isotropic interior solution by reducing the isotropy equation to quadratures. Finally we analyse the exact solution as a shell-type stellar configuration, examine its causal and stability properties, energy conditions, active gravitational mass and compactness, and discuss matching to the exterior vacuum solution together with its implications for relativistic stellar structure.

The remainder of this paper is organized as follows. Sec. \ref{sec:field} presents the gravitational action, Vegh reference metric, and anisotropic field equations. Sec. \ref{sec:tov} derives the modified TOV equation. Secs. \ref{sec:vacuum} and \ref{sec:birkhoff} investigate the vacuum exterior and establish the Birkhoff-type theorem. Secs. \ref{sec:exact} and \ref{sec:matching} develop the exact interior solution and its exterior matching. Sec. \ref{sec:physanal} examines the physical properties and viability of the model. Sec. \ref{sec:MR} investigates mass--radius relations and observational constraints, while Secs. \ref{sec:eos} and \ref{sec:numerical} describe the adopted EOSs and numerical methods. Finally, Sec. \ref{sec:limits} discusses limitations and future prospects, and Sec. \ref{sec:conc} presents the conclusions.

\section{Stellar Structure Equations in the Vegh gauge}
\label{sec:field}

The dRGT massive gravity action in four dimensions is
\begin{equation}
\mathcal{S}=-\frac{1}{16\pi}\int d^{4}x\sqrt{-g}\left[\mathcal{R}
+m^{2}\sum_{i=1}^{4}c_{i}\,\mathcal{U}_{i}(g,f)\right]+S_{\rm matter},
\label{Action}
\end{equation}
where \(\mathcal{R}\) is the Ricci scalar, \(m\) the graviton mass, \(g=\det g_{ab}\), and \(c_i\) are real coupling constants. The interaction potentials \(\mathcal{U}_i\) are symmetric polynomials of the eigenvalues of the matrix \(\mathcal{K}^{b}_{a}=\sqrt{g^{ac}f_{cb}}\), with \(f_{ab}\) a fixed reference (fiducial) metric \cite{drgt}. Explicitly,
\begin{align}
\mathcal{U}_{1} &= [\mathcal{K}], \\
\mathcal{U}_{2} &= [\mathcal{K}]^{2}-[\mathcal{K}^{2}], \\
\mathcal{U}_{3} &= [\mathcal{K}]^{3}-3[\mathcal{K}][\mathcal{K}^{2}]+2[\mathcal{K}^{3}], \\
\mathcal{U}_{4} &= [\mathcal{K}]^{4}-6[\mathcal{K}^{2}][\mathcal{K}]^{2}+8[\mathcal{K}^{3}][\mathcal{K}]+3[\mathcal{K}^{2}]^{2}-6[\mathcal{K}^{4}],
\end{align}
where \([\cdot]\) denotes the matrix trace. The square-root construction is engineered to eliminate the Boulware–Deser ghost \cite{drgt,hassan1,hassan2}.

Varying the action with respect to the physical metric \(g_{ab}\) yields the field equations
\begin{equation}
G^{b}_{a}+m^{2}\chi^{b}_{a}=\kappa\,T^{b}_{a},\qquad \kappa=\frac{8\pi G}{c^{4}},
\label{FE}
\end{equation}
where \(G_{ab}\) is the Einstein tensor and \(T_{ab}\) the matter energy-momentum tensor. The massive interaction tensor \(\chi_{ab}\) is given by
\begin{align}
\chi_{ab}=&-\frac{c_{1}}{2}\left(\mathcal{U}_{1}g_{ab}-\mathcal{K}_{ab}\right)
-\frac{c_{2}}{2}\left(\mathcal{U}_{2}g_{ab}-2\mathcal{U}_{1}\mathcal{K}_{ab}+2\mathcal{K}^{2}_{ab}\right) \nonumber \\
&-\frac{c_{3}}{2}\left(\mathcal{U}_{3}g_{ab}-3\mathcal{U}_{2}\mathcal{K}_{ab}+6\mathcal{U}_{1}\mathcal{K}^{2}_{ab}-6\mathcal{K}^{3}_{ab}\right) \nonumber \\
&-\frac{c_{4}}{2}\left(\mathcal{U}_{4}g_{ab}-4\mathcal{U}_{3}\mathcal{K}_{ab}+12\mathcal{U}_{2}\mathcal{K}^{2}_{ab}-24\mathcal{U}_{1}\mathcal{K}^{3}_{ab}+24\mathcal{K}^{4}_{ab}\right).
\label{chi}
\end{align}
In the GR limit \(m\to0\) the massive sector vanishes and we recover the Einstein equations.

We consider a static, spherically symmetric spacetime with line element
\begin{equation}
ds^{2}=-e^{2\nu(r)}dt^{2}+e^{2\lambda(r)}dr^{2}+r^{2}(d\theta^{2}+\sin^{2}\!\theta\,d\phi^{2}),
\label{metric}
\end{equation}
where \(\nu(r)\) and \(\lambda(r)\) are the gravitational potentials. In the following, we adopt four-dimensional geometrised units $G=c=1$ and signature $(-,+,+,+)$. 

Following Vegh \cite{vegh} and subsequent works \cite{cai,hendi}, we adopt the degenerate reference metric
\begin{equation}
f_{ab}=\mathrm{diag}\bigl(0,\,0,\,C^{2},\,C^{2}\sin^{2}\!\theta\bigr),
\label{Vegh}
\end{equation}
with \(C>0\) a constant carrying the dimension of length. This rank‑2 metric is non‑invertible and explicitly breaks Lorentz invariance, yet it yields non‑trivial vacuum solutions and remains free of ghost instabilities within the dRGT construction \cite{vegh,cai}. Substituting (\ref{metric}) and (\ref{Vegh}) into the definition of \(\mathcal{K}^{b}_{a}\) gives the non‑vanishing interaction potentials
\begin{equation}
\mathcal{U}_{1}=\frac{2C}{r},\qquad \mathcal{U}_{2}=\frac{2C^{2}}{r^{2}},\qquad \mathcal{U}_{i}=0\;\;(i>2).
\label{Ui}
\end{equation}
Thus only \(c_1\) and \(c_2\) contribute; the higher couplings \(c_3,c_4\) play no role for this reference metric.

The stellar interior is modelled as an anisotropic fluid with energy-momentum tensor
\[
T_{ab}=(\rho+p_{t})u_{a}u_{b}+p_{t}g_{ab}+(p_{r}-p_{t})\eta_{a}\eta_{b},
\]
where \(\rho\) is the energy density, \(p_r\) and \(p_t\) the radial and tangential pressures, \(u^{a}\) the four‑velocity (\(u^{a}u_{a}=-1\)), and \(\eta^{a}\) the unit spacelike vector in the radial direction. Isotropy \(p_r=p_t=p\) recovers a perfect fluid. Inserting the metric (\ref{metric}) and the potentials (\ref{Ui}) into the field equations (\ref{FE}) yields the explicit components. After simplification, the \(tt\), \(rr\) and angular components become
\begin{align}
\kappa r^{2}\rho &= e^{-2\lambda}(2r\lambda'-1)+\alpha+\gamma r, \label{201a}\\
\kappa r^{2}p_{r} &= e^{-2\lambda}(2r\nu'+1)-\alpha-\gamma r, \label{201b}\\
\kappa r^{2}p_{t} &= e^{-2\lambda}\!\bigl(r\nu'+r^{2}\nu'^{2}-r\lambda'-r^{2}\lambda'\nu'+r^{2}\nu''\bigr)-\tfrac{1}{2}\gamma r, \label{201c}
\end{align}
where primes denote \(d/dr\). The composite parameters
\begin{equation}
\alpha = 1+m^{2}C^{2}c_{2},\qquad \gamma = m^{2}c_{1}C,
\label{params}
\end{equation}
encapsulate the massive gravity corrections. In the GR limit \(m\to0\) we have \(\alpha=1,\ \gamma=0\) and the standard Einstein equations are recovered.

The condition for isotropic pressure, \(p_r = p_t\), is obtained by subtracting (\ref{201b}) from (\ref{201c}):
\begin{equation}
e^{-2\lambda}\!\left[r^{2}(\nu''+\nu'^{2}-\nu'\lambda')-r(\nu'+\lambda')-1\right]+\alpha+\tfrac{1}{2}\gamma r=0.
\label{isotropy}
\end{equation}
This is a second‑order nonlinear ODE linking the two metric potentials. To make progress, we introduce the canonical transformation
\begin{equation}
x = K r^{2},\qquad e^{-2\lambda}=Z(x),\qquad e^{2\nu}=y^{2}(x),
\label{canonical}
\end{equation}
where \(K>0\) is a free scaling parameter. This transformation eliminates the explicit \(r\) dependence and casts the isotropy condition into a more tractable form. After straightforward algebra, Eq. (\ref{isotropy}) becomes
\begin{equation}
4x^{2}Z\ddot{y}+2x^{2}\dot{Z}\dot{y}+\left(\dot{Z}x-Z+\alpha+\beta\sqrt{x}\right)y=0,
\label{master}
\end{equation}
where dots denote \(d/dx\) and we have defined
\begin{equation}
\beta = \frac{\gamma}{2\sqrt{K}} = \frac{m^{2}c_{1}C}{2\sqrt{K}}.
\label{beta_def}
\end{equation}

Eq.~(\ref{master}) constitutes the central master equation governing isotropic stellar models in Vegh--dRGT massive gravity, with the term $\beta\sqrt{x}$ arising directly from the linear $\gamma r$ contribution to the field equations and vanishing in the massless limit $m=0$. In particular, setting $m=0$, corresponding to $\beta=0$ and $\alpha=1$, recovers the well-known Wyman--Durgapal form of the GR isotropy equation \cite{wyman,lake}:
\begin{equation}
4x^{2}Z\ddot{y}+2x^{2}\dot{Z}\dot{y}
+(\dot{Z}x-Z+1)y=0.
\end{equation}
The scaling parameter $K$ remains arbitrary and can be chosen to simplify the boundary conditions or absorb constants appearing in exact solutions. Finally, the energy density and isotropic pressure in the canonical variables are given by
\begin{align}
\frac{\kappa\rho}{K} &= -2\dot{Z}-\frac{Z-\alpha}{x}
+\frac{2\beta}{\sqrt{x}}, \label{rho}\\
\frac{\kappa p}{K} &= \frac{4Z\dot{y}}{y}+\frac{Z-\alpha}{x}
-\frac{2\beta}{\sqrt{x}}, \label{p}
\end{align}
which reduce to their standard GR expressions for $\alpha=1$ and $\beta=0$. These relations provide the foundation for the subsequent analysis.

\section{Modified TOV Equation}
\label{sec:tov}

From (\ref{201a}) we identify the generalised mass function
\begin{equation}
e^{-2\lambda}=1-\frac{2GM}{c^{2}r}+m^{2}C\!\left(\frac{c_{1}r}{2}+c_{2}C\right),
\label{mass_fn}
\end{equation}
where $M(r)=\int_{0}^{r}4\pi r^{\prime 2}\rho\,dr^{\prime}$ is the active gravitational mass interior to $r$. The massive gravity correction introduces a linear term $\propto m^{2}c_{1}Cr$ and a constant offset $\propto m^{2}c_{2}C^{2}$ relative to the Schwarzschild form.

Using (\ref{201b}) to eliminate $\nu'$, and invoking energy-momentum conservation $T^{ab}{}_{;b}=0$,
\begin{equation}
p'_{r}=-(p_{r}+\rho)\nu'+\frac{2}{r}(p_{t}-p_{r}),
\label{hydro}
\end{equation}
we obtain the modified TOV equation
\begin{widetext}
\begin{equation}
p'_{r}=(c^{2}\rho+p_{r})\frac{c^{2}GM+4\pi Gr^{3}p_{r}+\tfrac{1}{4}c^{4}m^{2}c_{1}Cr^{2}}{c^{2}r\!\left[2GM-c^{2}r(m^{2}c_{2}C^{2}+1)-\tfrac{1}{2}c^{2}m^{2}c_{1}Cr^{2}\right]}+\frac{2}{r}(p_{t}-p_{r}).
\label{TOV}
\end{equation}
\end{widetext}
Setting $m=0$ and $p_{t}=p_{r}=p$ recovers the standard TOV equation of GR.

For numerical work with nuclear EOSs it is convenient to introduce dimensionless variables following Yang \emph{et al.} \cite{yang},
\begin{equation}
p(r)=\epsilon_{0}\hat{p}(r),\qquad\rho(r)=\frac{\epsilon_{0}}{c^{2}}\hat{\rho}(r),\qquad M(r)=M_{\odot}\hat{M}(r),
\end{equation}
where $\epsilon_{0}=1\,\mathrm{MeV\,fm^{-3}}$ and $M_{\odot}$ is the solar mass. Eq. (\ref{TOV}) then takes the form
\begin{equation}
\hat{p}'_{r}=-\frac{\kappa_{1}\hat{M}}{r^{2}}\,
\frac{(\hat{\rho}+\hat{p}_{r})\!\left(1+\dfrac{\kappa_{2}r^{3}\hat{p}_{r}}{\hat{M}}+\dfrac{m^{2}c_{1}Cr^{2}}{4\kappa_{1}\hat{M}}\right)}
{1+m^{2}c_{2}C^{2}+\dfrac{1}{2}m^{2}c_{1}Cr-\dfrac{2\kappa_{1}\hat{M}}{r}}
+\frac{2}{r}(\hat{p}_{t}-\hat{p}_{r}),
\label{TOVdim}
\end{equation}
where $\hat{M}'=\kappa_{2}r^{2}\hat{\rho}$, $\kappa_{1}=GM_{\odot}/c^{2}\approx1.475\,\mathrm{km}$, and $\kappa_{2}=4\pi\epsilon_{0}/(c^{2}M_{\odot})\approx1.125\times10^{-5}\,\mathrm{km}^{-3}$.

The massive gravity parameters $(m,c_{1},c_{2},C)$ appear as additive corrections to the standard TOV denominators and numerators. In the limit $m\to 0$ Eq. (\ref{TOVdim}) reduces to the standard dimensionless GR TOV equation used in neutron-star mass-radius computations \cite{lattimer,ozel}.

\section{Vacuum spacetime}
\label{sec:vacuum}

For a vacuum exterior we set \(\rho = p = 0\) in the field equations.  In terms of the canonical variables \((x, Z, y)\) introduced in (\ref{canonical}), the vanishing of density and pressure gives
\begin{align}
2\dot Z + \frac{Z-\alpha}{x} - \frac{2\beta}{\sqrt{x}} &= 0, \label{vac1}\\
\frac{4Z\dot y}{y} + \frac{Z-\alpha}{x} - \frac{2\beta}{\sqrt{x}} &= 0. \label{vac2}
\end{align}
Eq. (\ref{vac1}) is a first‑order linear ODE for \(Z(x)\)  general solution is
\begin{equation}
Z(x) = \alpha + \beta\sqrt{x} + \frac{C_1}{\sqrt{x}},
\label{Zsol}
\end{equation}
where \(C_1\) is an integration constant.  Substituting (\ref{Zsol}) into (\ref{vac2}) yields
\[
\frac{\dot y}{y} = \frac{\dot Z}{2Z},
\]
which integrates immediately to
\begin{equation}
y^2(x) = C_0\,Z(x),
\label{ysol}
\end{equation}
with \(C_0\) another constant.  The constant \(C_0\) can be absorbed into a rescaling of the time coordinate, so we may set \(C_0 = 1\) without loss of generality. 
Returning to the areal radius \(r\) via \(x = K r^2\) (recall \(K>0\) is a free scaling parameter), we obtain
\[
Z(r) = \alpha + \beta\sqrt{K}\, r + \frac{C_1}{\sqrt{K}\, r}.
\]
Recalling from (\ref{beta_def}) that \(\beta\sqrt{K} = \gamma/2\), and defining
\begin{equation}
-2M = \frac{C_1}{\sqrt{K}},
\end{equation}
we arrive at
\begin{equation}
Z(r) = \alpha + \frac{\gamma}{2}\, r - \frac{2M}{r}.
\label{Zr}
\end{equation}
Note the factor \(1/2\): the linear coefficient of the exterior metric is
\(\gamma/2 = m^2c_1C/2\), consistent with the mass function (\ref{mass_fn}),
and one may verify directly that (\ref{Zr}) annihilates all three field
Eqs. (\ref{201a})--(\ref{201c}) in vacuum, whereas a linear term
\(\gamma r\) does not.
The full exterior line element therefore takes the compact form
\begin{eqnarray}
ds^2 = -\left(\alpha + \frac{\gamma}{2} r - \frac{2M}{r}\right)dt^2 
+ \left(\alpha + \frac{\gamma}{2} r - \frac{2M}{r}\right)^{-1} dr^2 \nonumber\\+ r^2 d\Omega^2,~~~
\label{exterior}
\end{eqnarray}
where \(d\Omega^2 = d\theta^2 + \sin^2\theta\, d\phi^2\).

Some remarks about the exterior vacuum solution are warranted. 
 When \(m \to 0\) we have \(\alpha \to 1\) and \(\gamma \to 0\), and (\ref{exterior}) reduces exactly to the Schwarzschild metric.
 The metric is manifestly static (no \(dt\,dr\) cross term).  This is a non‑trivial consequence of spherical symmetry together with the Vegh reference metric.
 For large \(r\), \(g_{tt} \approx -(\alpha + \gamma r/2)\).  Unless \(\gamma = 0\) and \(\alpha = 1\), the spacetime is not asymptotically flat.  The linear term \(\gamma r/2\) is a distinctive massive‑gravity signature.
The quantity \(\alpha = 1 + m^2 C^2 c_2\) shifts the effective Newtonian potential.  For \(c_2 > 0\) this mimics a cosmological constant at large distances.
 The Eq. \(Z(r)=0\) is equivalent to \(\tfrac{1}{2}\gamma r^2 + \alpha r - 2M = 0\), a quadratic in \(r\).  Hence at most two positive roots exist, giving up to two horizons (e.g., a black hole event horizon and possibly a cosmological‑like horizon).  For the stellar exterior, we require \(Z(r) > 0\) in the matching region; the precise parameter range is determined by the interior solution. Thus the vacuum exterior in Vegh–dRGT massive gravity is \emph{necessarily static and of Schwarzschild type} (containing the usual \(-2M/r\) term), but with two additional massive‑gravity imprints: a constant shift \(\alpha\) and a linear radial term \(\gamma r/2\).  A complete analysis of black hole solutions arising from this metric (thermodynamics, geodesics, stability) is beyond the scope of this paper but will be pursued in a forthcoming work.

\section{A Birkhoff-type theorem in Vegh--dRGT gravity}
\label{sec:birkhoff}

In GR, the Jebsen–Birkhoff theorem states that any spherically symmetric vacuum solution is necessarily static and given by the Schwarzschild metric.  In massive gravity the situation is more subtle because the reference metric breaks general covariance explicitly.  Nevertheless, for the Vegh reference metric (\ref{Vegh}) we can establish an analogous result.

{\bf Theorem}:  
Consider the dRGT massive gravity action (\ref{Action}) with the degenerate Vegh reference metric (\ref{Vegh}).  Any spherically symmetric vacuum solution (\(\rho = p_r = p_t = 0\)) of the field equations (\ref{FE}) is static and takes the form
\begin{eqnarray}
ds^2 = -\left(\alpha + \frac{\gamma}{2} r - \frac{2M}{r}\right)dt^2 + \left(\alpha + \frac{\gamma}{2} r - \frac{2M}{r}\right)^{-1} dr^2 \nonumber\\+ r^2 d\Omega^2,~~~
\label{BHmetric}
\end{eqnarray}
where \(\alpha = 1 + m^2 C^2 c_2\), \(\gamma = m^2 c_1 C\), and \(M\) is a constant (the active gravitational mass).  In the massless limit \(m \to 0\) this reduces to the Schwarzschild metric.

\bigskip 

{\bf Proof}: For a static, spherically symmetric metric of the form (\ref{metric}), the vacuum field equations reduce to the system (\ref{vac1})–(\ref{vac2}) derived in Section~\ref{sec:vacuum}.  Eq. (\ref{vac1}) is a first‑order linear ODE for \(Z(x) = e^{-2\lambda}\):
\[
2\dot Z + \frac{Z-\alpha}{x} - \frac{2\beta}{\sqrt{x}} = 0.
\]
Its general solution is
\[
Z(x) = \alpha + \beta\sqrt{x} + \frac{C_1}{\sqrt{x}},
\]
with \(C_1\) an integration constant.  Eq. (\ref{vac2}) then forces \(\dot y / y = \dot Z/(2Z)\), so that \(y^2 \propto Z(x)\).  Absorbing the proportionality constant into a time reparametrisation gives \(y^2 = Z(x)\).  Converting back to the areal radius \(r\) via \(x = K r^2\), recalling \(\beta\sqrt{K} = \gamma/2\), and defining \(-2M = C_1/\sqrt{K}\) yields the line element (\ref{BHmetric}).  The solution is manifestly static because all metric functions depend only on \(r\) and there is no \(dt\,dr\) cross term.  This completes the proof.

We make a few observations about this theorem. 
 The theorem does not assume asymptotic flatness; the linear term \(\gamma r/2\) is a genuine massive‑gravity modification.  When \(\gamma > 0\) the spacetime is not asymptotically flat but approaches a linearly growing potential.
Further the constant shift \(\alpha\) renormalises the Newtonian potential.  For \(c_2 > 0\) it acts like a positive cosmological constant at large distances.
Additionally the horizon structure follows from the quadratic equation \(\tfrac{1}{2}\gamma r^2 + \alpha r - 2M = 0\), which can yield zero, one, or two positive roots.  A detailed analysis of black hole solutions is deferred to future work. Finally it is interesting to note that if one artificially imposes \(\rho = \text{constant}\) (not vacuum), the field equations give
\[
Z(r) = \alpha + \frac{\gamma}{2} r - \frac{2M}{r} - \frac{\kappa\rho}{3} r^2,
\]
which is a Schwarzschild–(anti-)de Sitter–linear combination.  This is not a Birkhoff result but merely a constant‑density solution; it does not affect the uniqueness of the vacuum exterior.

A more general Birkhoff‑type theorem for dRGT massive gravity with a rank‑\(n\) degenerate reference metric in \((2+n)\) dimensions was proved by Cao, Peng, and Zhang \cite{cao}.  Our Theorem~1 provides the explicit four‑dimensional realisation for the Vegh reference metric, confirming that spherical symmetry forces the vacuum exterior to be static and of Schwarzschild type (with linear and constant corrections).  Thus the Vegh sector respects the spirit of the Jebsen–Birkhoff theorem, albeit with a modified metric form.


\section{Exact isotropic interior solution} \label{sec:exact}

We now construct a new exact isotropic interior solution by simplifying the master isotropy equation (\ref{master}).  The key idea is to choose the spatial potential \(Z(x)\) so that the coefficient of \(y\) in (\ref{master}) vanishes, thereby reducing the equation to a simple integrable form.

Recall that the master equation is
\[
4x^{2}Z\ddot{y}+2x^{2}\dot{Z}\dot{y}+\bigl(\dot{Z}x-Z+\alpha+\beta\sqrt{x}\bigr)y=0.
\]
Despite its simplicity in comparison to the $m = 0$ Einstein case, the standard approaches used in the literature to generate over 120 exact solutions for isotropic spherical stars do not work in such a straightforward way in the present context. While we continue to pursue such approaches in future work it is possible to find an exact solution through a simplification very similar to the approach of Tolman \cite{tolman}.  If we impose 
\begin{equation}
\dot{Z} - \frac{Z}{x} + \frac{\alpha}{x} + \frac{\beta}{\sqrt{x}} = 0,
\label{Z_ansatz_ode}
\end{equation}
then the term multiplying \(y\) vanishes identically, and the master equation reduces to
\begin{equation}
4x^{2}Z\ddot{y}+2x^{2}\dot{Z}\dot{y}=0.
\label{reduced_master}
\end{equation}
which is effectively a first‑order linear ODE for \(Z(x)\).  Its general solution is
\begin{equation}
Z(x) = \alpha + 2\beta\sqrt{x} + K_2 x,
\label{Z_exact}
\end{equation}
where \(K_2\) is an integration constant (the factor \(2\) is conventional).  Substituting (\ref{Z_exact}) into (\ref{reduced_master}) and dividing by \(2x^{2}\) gives
\[
2Z\ddot{y} + \dot{Z}\dot{y} = 0.
\]
This can be written as \(\frac{d}{dx}\bigl( Z^{1/2} \dot{y} \bigr) = 0\) (up to a factor).  Indeed, one verifies that
\[
\frac{d}{dx}\bigl( Z^{1/2} \dot{y} \bigr) = Z^{1/2}\ddot{y} + \frac{\dot{Z}}{2\sqrt{Z}}\dot{y},
\]
so the Eq. \(2Z\ddot{y} + \dot{Z}\dot{y}=0\) is equivalent to \(\frac{d}{dx}\bigl( Z^{1/2} \dot{y} \bigr) = 0\).  Hence
\begin{equation}
Z^{1/2} \dot{y} = \text{constant} =: \frac{K_3}{2},
\label{first_integral}
\end{equation}
where the factor \(1/2\) is introduced for later convenience.  Integrating once more yields
\begin{equation}
y(x) = \frac{K_3}{2} \int \frac{dx}{\sqrt{Z(x)}} + K_4,
\label{y_exact_integral}
\end{equation}
with \(K_4\) a second integration constant.

The integral in (\ref{y_exact_integral}) can be evaluated in closed form.  Write
\[
Z(x) = \alpha + 2\beta\sqrt{x} + K_2 x = K_2\left(\sqrt{x} + \frac{\beta}{K_2}\right)^2 + \alpha - \frac{\beta^2}{K_2}.
\]
The antiderivative depends on the sign of the discriminant \(\Delta = \alpha K_2 - \beta^2\).  For the generic case \(\Delta \neq 0\), one obtains
\begin{equation}
\int\frac{dx}{\sqrt{Z(x)}}
= \frac{2\sqrt{Z(x)}}{K_2} - \frac{2\beta}{K_2}\,J(x),
\label{antider}
\end{equation}
where
\begin{align}
J(x) &= \frac{1}{\sqrt{K_2}}\,
\ln\!\left( K_2\sqrt{x} + \beta + \sqrt{K_2 Z(x)} \right), \qquad K_2 > 0, \label{y_pos}\\
J(x) &= -\frac{1}{\sqrt{-K_2}}\,
\arcsin\!\left( \frac{K_2\sqrt{x} + \beta}{\sqrt{\beta^2 - \alpha K_2}} \right), \qquad K_2 < 0, \label{y_neg}
\end{align}
so that \(y(x) = \tfrac{K_3}{2}\bigl[\,2\sqrt{Z}/K_2 - (2\beta/K_2)J\,\bigr] + K_4\),
with analogous expressions for the special case \(K_2 = 0\).  Both branches
have been verified by direct differentiation.  For definiteness we work with
the case \(K_2 > 0\) in what follows.

It is important to note that positivity of \(Z(x)\) is not automatic.  Since
\[
Z(x) = K_2\left(\sqrt{x} + \frac{\beta}{K_2}\right)^2 + \alpha - \frac{\beta^2}{K_2},
\]
the sign depends on the parameters and the interval of \(x\).  Physical viability requires \(Z(x) > 0\) on the domain of interest.

\subsection{Thermodynamic variables of the exact solution}
\label{sec:thermovars}

Using \eqref{rho}--\eqref{p} together with \eqref{Z_exact} and the
relation \(\dot{y} = K_3/(2\sqrt{Z})\) from \eqref{first_integral},
the density and pressure of the exact solution are
\begin{align}
\frac{\kappa}{K}\rho &= -3K_2 - \frac{2\beta}{\sqrt{x}}, \label{rho_exact}\\
\frac{\kappa}{K}p &= \frac{2K_3\sqrt{Z}}{y} + K_2,
\label{p_exact}
\end{align}
In (\ref{p_exact}) we used the identity \((Z-\alpha)/x - 2\beta/\sqrt{x} = K_2\),
which holds exactly for the potential (\ref{Z_exact}); \(y\) is the explicit
function given below (\ref{y_pos})--(\ref{y_neg}).
The density depends only on $K_2$ and $\beta$, independent of $K_3$ and
$K_4$.  For $\beta \neq 0$ the density diverges as $x \to 0$; the
solution is therefore valid only on $x \in [x_0, x_b]$ with $x_0 > 0$
(the shell domain).  The adiabatic sound speed $v_s^2/c^2 = dp/d\rho$,
the adiabatic index $\Gamma = [(\rho+p)/p]\,dp/d\rho$, and the
energy-condition combinations follow from (\ref{rho_exact})--(\ref{p_exact})
by elementary differentiation; the resulting closed forms are lengthy and
unilluminating, and since the detailed physical analysis of
Section~\ref{sec:physanal} is carried out for the second solution family
derived below, we do not display them here.
The weak, strong and dominant energy conditions and the Chandrasekhar
stability requirement $\Gamma > 4/3$~\cite{chandrasekhar,glass} are
assessed numerically in Section~\ref{sec:physanal} for the family
actually analysed there.  The modified Chandrasekhar
criterion in Vegh--dRGT gravity (accounting for graviton degrees of
freedom in the perturbation equations) will be treated in the companion
paper~\cite{paper2}.

The active gravitational mass enclosed within areal radius $r=\sqrt{x/K}$ is
\begin{equation}
M(x) = -\frac{4\pi\,x(\beta + K_2\sqrt{x})}{\kappa\sqrt{K}}
= -\frac{x(\beta + K_2\sqrt{x})}{2\sqrt{K}},
\label{mass_exact}
\end{equation}
Physical configurations require $M > 0$, constraining the sign of
$\beta + K_2\sqrt{x}$.

\subsection{A second family from a seed temporal potential}
\label{sec:seed}

A complementary and more flexible route exploits the observation that,
for a \emph{prescribed} temporal potential \(y(x)\), the master equation
(\ref{master}) is a \emph{linear first-order} ODE for the spatial
potential \(Z(x)\):
\begin{equation}
\bigl(2x^{2}\dot{y}+x\,y\bigr)\dot{Z}
+\bigl(4x^{2}\ddot{y}-y\bigr)Z
+\bigl(\alpha+\beta\sqrt{x}\bigr)y = 0.
\label{linearZ}
\end{equation}
Any seed \(y(x)\) therefore generates an exact solution by a single
quadrature.  The simple polynomial seed
\begin{equation}
y(x) = 1 + x^{3/2}
\label{seed32}
\end{equation}
turns out to admit a fully algebraic integral.  Substituting
(\ref{seed32}) into (\ref{linearZ}) gives
\[
\bigl(x+4x^{5/2}\bigr)\dot{Z}+\bigl(2x^{3/2}-1\bigr)Z
+\bigl(\alpha+\beta\sqrt{x}\bigr)\bigl(1+x^{3/2}\bigr)=0,
\]
whose general solution is
\begin{equation}
Z(x) = \frac{\alpha - 2\alpha x^{3/2} - \beta x^{2}
+ 2\beta\sqrt{x} + c_{8}\,x}{4x^{3/2}+1},
\label{Zseed}
\end{equation}
with \(c_{8}\) an integration constant.  We have verified symbolically
that the pair (\ref{seed32})--(\ref{Zseed}) satisfies the master equation
(\ref{master}) identically.  This is the solution family whose complete
physical analysis is presented in Section~\ref{sec:physanal}; the
associated thermodynamic variables are recorded there in
(\ref{eq:rho32})--(\ref{eq:p32}).  The linear reformulation
(\ref{linearZ}) opens a systematic route to further exact solutions:
every tractable seed \(y(x)\) yields a candidate model, in close analogy
with the algorithmic generation of solutions in GR.

\section{Matching to the vacuum exterior}
\label{sec:matching}

For a compact star of radius \(R\), the interior solution must join smoothly to the exterior vacuum metric (\ref{exterior}) at the boundary \(r = R\).  In terms of the canonical variable \(x = K r^2\), the boundary corresponds to \(x_b = K R^2\). The matching conditions for a perfect-fluid star with isotropic pressure require continuity of the metric potentials at the stellar boundary, namely \(Z_{\text{int}}(x_b)=Z_{\text{ext}}(x_b)\) and \(y_{\text{int}}(x_b)=y_{\text{ext}}(x_b)\). The continuity of their first derivatives, or equivalently the absence of a surface layer, is automatically ensured for a perfect fluid when the pressure vanishes at the boundary, which we impose through \(p(R)=0\). Furthermore, the mass function must remain continuous across the boundary, such that the interior mass evaluated at \(r=R\) coincides with the exterior mass parameter \(M\). From Section~\ref{sec:exact}, the interior solution is
\begin{align}
Z_{\text{int}}(x) &= \alpha + 2\beta\sqrt{x} + K_2 x, \label{Zint_match}\\
y_{\text{int}}(x) &= \frac{K_3}{2} \int \frac{dx}{\sqrt{Z_{\text{int}}(x)}} + K_4.
\end{align}
For the exterior, after absorbing a time rescaling, we have
\begin{align}
Z_{\text{ext}}(r) &= \alpha + \frac{\gamma}{2} r - \frac{2M}{r}, \qquad \frac{\gamma}{2} = \beta\sqrt{K},\\
y_{\text{ext}}(x) &= \sqrt{Z_{\text{ext}}(x)},
\end{align}
where we use \(x = K r^2\) so that \(r = \sqrt{x/K}\) and
\[
Z_{\text{ext}}(x) = \alpha + \beta\sqrt{x} - \frac{2M}{\sqrt{x/K}} = \alpha + \beta\sqrt{x} - 2M\sqrt{K}\, x^{-1/2}.
\]
Thus
\begin{equation}
Z_{\text{ext}}(x) = \alpha + \beta\sqrt{x} - \frac{2M\sqrt{K}}{\sqrt{x}}.
\label{Zext_match}
\end{equation}

At the boundary \(x = x_b\) we require
\[
Z_{\text{int}}(x_b) = Z_{\text{ext}}(x_b), \qquad
y_{\text{int}}(x_b) = y_{\text{ext}}(x_b) = \sqrt{Z_{\text{ext}}(x_b)}.
\]
Additionally, the pressure must vanish at the surface.  Using (\ref{p_exact}) with \(\dot{y} = K_3/(2\sqrt{Z})\),
\[
p(R) = 0 \quad \Longrightarrow \quad \frac{4Z\dot{y}}{y} + \frac{Z-\alpha}{x} - \frac{2\beta}{\sqrt{x}} = 0.
\]
Substituting \(\dot{y} = K_3/(2\sqrt{Z})\) gives
\begin{equation}
\frac{2K_3\sqrt{Z}}{y} + \frac{Z-\alpha}{x} - \frac{2\beta}{\sqrt{x}} = 0.
\label{p0_condition}
\end{equation}

The interior solution contains three unknown integration constants, \(K_2\), \(K_3\), and \(K_4\), which are determined by imposing the matching conditions at the stellar boundary \(x=x_b\). First, continuity of the interior and exterior metric potentials, Eqs.~(\ref{Zint_match}) and (\ref{Zext_match}), at \(x=x_b\) gives
\[
\alpha+2\beta\sqrt{x_b}+K_2x_b
=\alpha+\beta\sqrt{x_b}
-\frac{2M\sqrt{K}}{\sqrt{x_b}}.
\]
Solving for \(K_2\), we obtain
\begin{equation}
K_2=-\frac{\beta}{\sqrt{x_b}}
-\frac{2M\sqrt{K}}{x_b^{3/2}}.
\label{K2_match}
\end{equation}
Furthermore, imposing the vanishing-pressure condition \(p_0(x_b)=0\), as follows from Eq.~(\ref{p0_condition}), yields
\[
\frac{2K_3\sqrt{Z_b}}{y_b}
+\frac{Z_b-\alpha}{x_b}
-\frac{2\beta}{\sqrt{x_b}}=0,
\]
where \(Z_b=Z_{\text{int}}(x_b)=Z_{\text{ext}}(x_b)\) and \(y_b=\sqrt{Z_b}\), as required by the exterior matching condition. Consequently, the above relation becomes
\[
2K_3+\frac{Z_b-\alpha}{x_b}
-\frac{2\beta}{\sqrt{x_b}}=0,
\]
from which
\begin{equation}
K_3=\frac{\beta}{\sqrt{x_b}}
-\frac{Z_b-\alpha}{2x_b}.
\label{K3_match}
\end{equation}
Using Eq.~(\ref{Zext_match}), the boundary value is expressed as
\[
Z_b=\alpha+\beta\sqrt{x_b}
-\frac{2M\sqrt{K}}{\sqrt{x_b}}.
\]
Substituting this expression into Eq.~(\ref{K3_match}) gives
\begin{equation}
K_3=\frac{\beta}{2\sqrt{x_b}}
+\frac{M\sqrt{K}}{x_b^{3/2}},
\label{K3_simple}
\end{equation}
which recovers the familiar general relativistic expression \(K_3=M\sqrt{K}/x_b^{3/2}\) in the limit \(\beta=0\). Finally, continuity of the metric potential \(y\) requires \(y_{\text{int}}(x_b)=\sqrt{Z_b}\). From the integral representation of the interior solution, we have
\[
y_{\text{int}}(x_b)
=\frac{K_3}{2}\int_{x_0}^{x_b}
\frac{dx}{\sqrt{Z_{\text{int}}(x)}}+K_4,
\]
where \(x_0\) denotes a suitable lower integration limit, such as the stellar centre or a cutoff. Imposing the boundary condition determines the remaining integration constant as
\begin{equation}
K_4=\sqrt{Z_b}
-\frac{K_3}{2}\int_{x_*}^{x_b}
\frac{dx}{\sqrt{Z_{\text{int}}(x)}},
\label{K4_match}
\end{equation}
where \(x_*\) is chosen to ensure convergence of the integral; in particular, \(x_*>0\) may be adopted if the solution is singular at \(x=0\). The integral can be evaluated in closed form using the antiderivative given in Eqs.~(\ref{antider})--(\ref{y_neg}) of Section~\ref{sec:exact}, thereby determining \(K_4\) explicitly. Thus, all three integration constants are fixed by the boundary matching conditions, completing the determination of the interior solution.

\subsection{Physical interpretation and remaining analysis}

The exact solution presented above represents one of the simplest isotropic interior configurations in Vegh--dRGT massive gravity, with several noteworthy features. In particular, all metric functions and thermodynamic variables admit closed-form expressions in terms of elementary functions or elementary integrals. However, for generic nonzero values of \(\beta\), the energy density diverges at the centre \(x=0\), indicating the presence of a central singularity. This feature does not necessarily preclude physical applications, as the solution may describe a dense shell or an exterior region surrounding a more complicated configuration with a regular core. Furthermore, the parameters \(\alpha\) and \(\beta\) are determined by the massive gravity parameters \((m,c_1,c_2,C)\), whereas the integration constants \(K_2\), \(K_3\), and \(K_4\) provide additional freedom to satisfy the appropriate boundary conditions, such as matching the interior geometry to the vacuum exterior at a prescribed radius \(R\). Nevertheless, establishing the physical viability of the resulting configuration requires a more comprehensive investigation, including matching the interior solution to the vacuum exterior given in Eq.~(\ref{exterior}) at \(x=x_b\) through the appropriate junction conditions, examining the weak, strong, and dominant energy conditions (WEC, SEC, and DEC), and verifying the causality constraint \(0\leq dp/d\rho\leq 1\) throughout the relevant radial domain. In addition, the adiabatic index \(\Gamma\) should be evaluated to investigate stability against radial perturbations, while the radial profiles of the energy density, pressure, sound speed, and mass function should be examined graphically for representative choices of the model parameters.


\section{Physical Analysis of the Exact Interior Solution}
\label{sec:physanal}

\begin{figure}
    \centering
    \includegraphics[width=0.9\columnwidth,height=4.5cm]{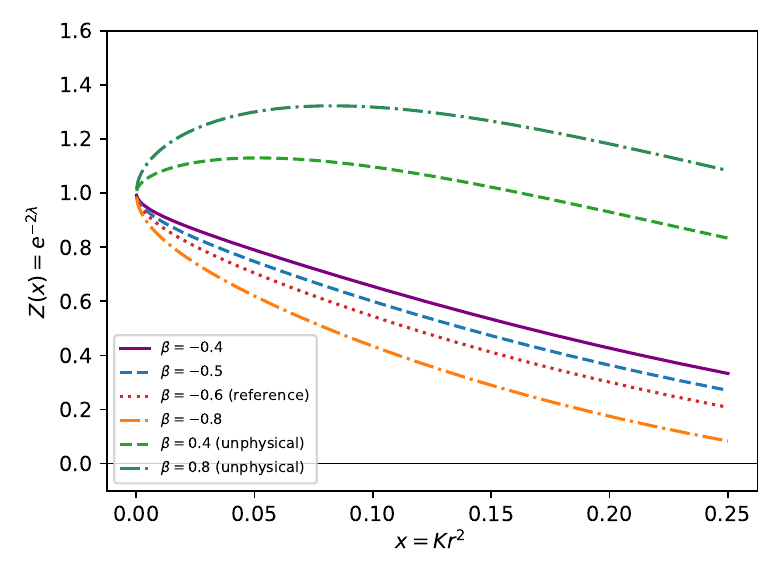}
    \vspace{-4mm}
    \caption{\scriptsize  Spatial metric potential $Z(x)=e^{-2\lambda}$ as a function
    of the canonical coordinate $x = Kr^2$ for $\beta\in\{-0.4,-0.5,-0.6,-0.8\}$
    (physical, decreasing curves) and $\beta\in\{+0.4,+0.8\}$ (unphysical,
    increasing curves).  More negative $\beta$ produces a steeper decline
    and a smaller stellar surface, encoding the compacting effect of the
    graviton mass.  The GR limit ($\beta=0$, $\alpha=1$) recovers the
    standard interior behaviour.}
    \label{fig:01_MetricPotential}
\end{figure}

\begin{figure}
    \centering
    \includegraphics[width=0.9\columnwidth,height=4.5cm]{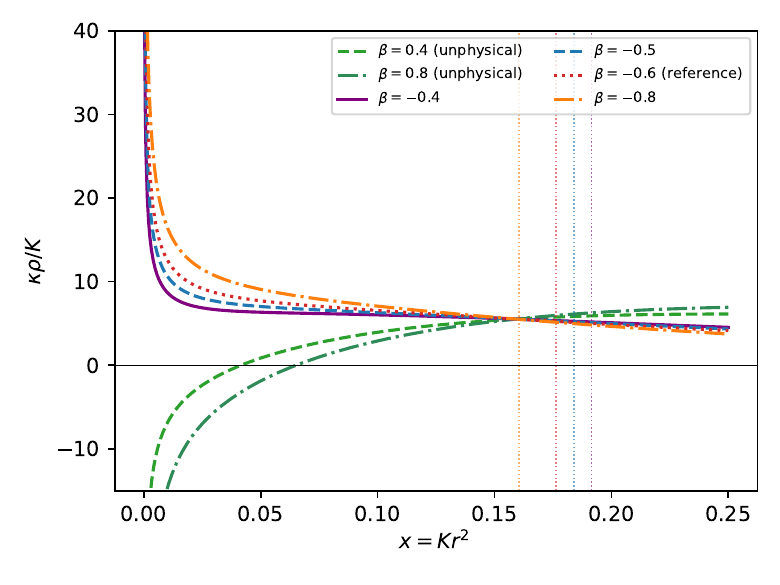}
    \vspace{-4mm}
    \caption{\scriptsize Dimensionless energy density $\kappa\rho/K$ vs.\ $x=Kr^2$.
    Vertical dashed lines mark the stellar surface (zero of pressure) for
    each $\beta<0$ case.  For $\beta<0$ (physical) the density is large
    and positive near the centre, decreasing monotonically outward.  For
    $\beta>0$ (unphysical) the density is negative near the origin,
    violating the weak energy condition.  More negative $\beta$ gives a
    higher central density and a smaller stellar radius.}
    \label{fig:02_Density}
\end{figure}

\begin{figure}
    \centering
    \includegraphics[width=0.9\columnwidth,height=4.5cm]{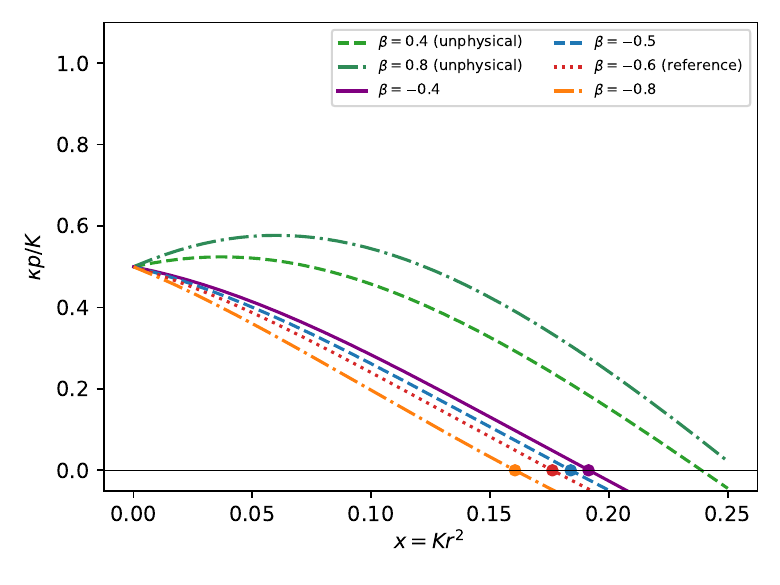}
    \vspace{-4mm}
    \caption{\scriptsize Dimensionless isotropic pressure $\kappa p/K$ vs.\ $x=Kr^2$.
    Filled circles mark the stellar surface $p(x_s)=0$ for each
    $\beta<0$ curve.  Physical configurations ($\beta<0$) show a
    monotonically decreasing pressure vanishing at the surface.
    Unphysical configurations ($\beta>0$) exhibit outwardly increasing
    pressure, precluding hydrostatic equilibrium.}
    \label{fig:03_Pressure}
\end{figure}
We now analyse in detail the seed-generated solution of
Section~\ref{sec:seed}, obtained from the master pressure-isotropy
equation~\eqref{master} via the ansatz $y(x) = 1 + x^{3/2}$.  The
spatial metric potential and thermodynamic variables are, in closed
form,
\begin{align}
Z(x) &= \frac{\alpha - 2\alpha x^{3/2} - \beta x^2 + 2\beta\sqrt{x} + c_8 x}
            {4x^{3/2}+1},
\label{eq:Z32}\\
\frac{\kappa\rho}{K} &=
  \frac{-2\beta - 3c_8\sqrt{x} + 24\alpha x^{5/2}
        + 29\beta x^{3/2} + 40\beta x^3 + 24\alpha x}
       {\sqrt{x}\,(4x^{3/2}+1)^2},
\label{eq:rho32}\\
\frac{\kappa p}{K} &=
  \frac{c_8\,(7x^{3/2}+1) + 3x\bigl(\beta(1-5x^{3/2})-6\alpha x\bigr)}
       {5x^{3/2}+4x^3+1}.
\label{eq:p32}
\end{align}
The parameter $\beta = m^2c_1C/(2\sqrt{K})$ is the single dimensionless
measure of the massive-gravity deformation; $\alpha = 1 + m^2C^2c_2$
is the constant shift from the $c_2$ coupling.  For $\beta \neq 0$, the
density diverges as $\rho \sim -2\beta/\sqrt{x}$ near $x = 0$: an
\emph{integrable} $x^{-1/2}$ singularity, so the enclosed mass remains
finite and the solution is physically meaningful on the annular domain
$x_{\rm match} \leq x \leq x_s$.  A regular core fluid is joined at
$x_{\rm match}$ via Darmois--Israel junction conditions~\cite{israel,darmois}.
All viability criteria apply only for $x > x_{\rm match}$.

Throughout this section we adopt the model units $\alpha = K = \kappa = 1$
with $c_8 = 1/2$.  A systematic scan of the parameter space reveals that
the joint viability requirements (metric regularity $Z>0$, positive and
monotone density and pressure, causality, and the energy conditions)
confine the coupling to a \emph{finite window}: for the fiducial values of
$\alpha$ and $c_8$ this window is approximately
$-0.8 \lesssim \beta \lesssim -0.4$.  Couplings that are too weak
($|\beta| \lesssim 0.35$) develop a superluminal sound speed in the deep
interior, while couplings that are too strong drive the potential $Z$
negative inside the pressure-supported region.  The interior physics thus
bounds the graviton coupling on \emph{both} sides --- a considerably
sharper statement than the sign constraint alone.  Values
$\beta \in \{-0.4,-0.5,-0.6,-0.8\}$ are used throughout; $\beta=-0.6$
is the paper reference value.  Positive values $\beta \in \{+0.4,+0.8\}$
are included solely to demonstrate their unphysicality, as established
in Sec.~\ref{sec:sign} below.

\subsection{Metric potential and shell geometry}
\label{sec:metric_pot}

Figure~\ref{fig:01_MetricPotential} shows the spatial metric potential
$Z(x) = e^{-2\lambda}$ for all six $\beta$ values.  This is the
$g^{rr}$ component and must be strictly positive throughout the shell.
Its values at the surface $x_s$ and the inner boundary $x_{\rm match}$
set the exterior and core matching conditions respectively.

For $\beta < 0$, $Z$ starts at $Z(0) = \alpha$ (the $c_2$-coupling
constant shift, equal to unity in the GR limit) and decreases
monotonically outward.  More negative $\beta$ produces a steeper
decline and a smaller surface radius, directly encoding the
compacting effect of the graviton mass: a larger $|m^2 c_1 C|$
produces a more compact shell.  Within the viability window
$-0.8 \lesssim \beta \lesssim -0.4$ the potential remains strictly
positive throughout the shell, $Z_{\min}$ ranging from $0.44$ at
$\beta=-0.4$ down to $0.26$ at $\beta=-0.8$; outside the window
(e.g.\ $\beta = -3$) $Z$ vanishes \emph{inside} the pressure-supported
region and the configuration must be discarded.
\begin{figure}
    \centering
    \includegraphics[width=0.9\columnwidth,height=4.5cm]{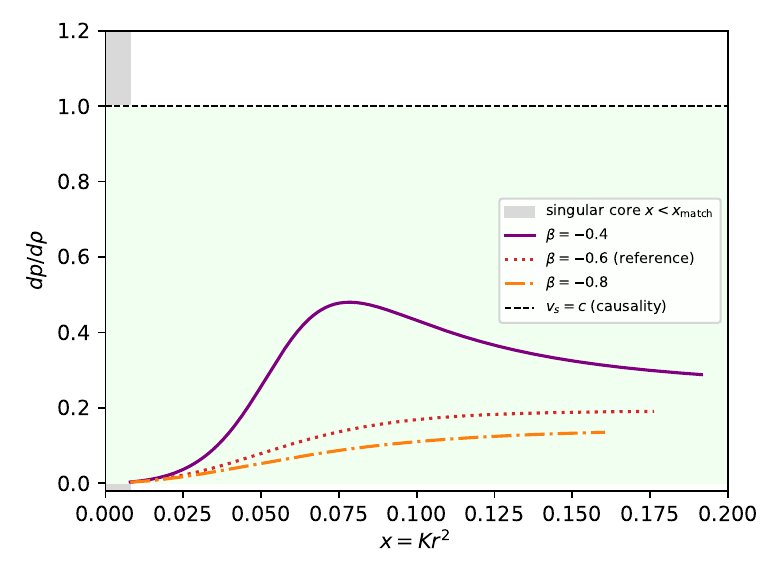}
    \vspace{-4mm}
    \caption{\scriptsize Adiabatic sound speed index $v_s^2/c^2 = dp/d\rho$ for
    $\beta\in\{-0.4,-0.6,-0.8\}$.  The grey-shaded region ($x < x_{\rm match}$)
    is the singular core, excluded from physical interpretation.  The
    green band ($0 \leq dp/d\rho \leq 1$) is the causally admissible
    region.  All three curves lie well within the causal band throughout
    the physical shell, confirming sub-luminal signal propagation.}
    \label{fig:04_SoundSpeed}
\end{figure}

\subsection{Thermodynamic profiles: density and pressure}
\label{sec:thermo}

Figures~\ref{fig:02_Density} and~\ref{fig:03_Pressure} show the
dimensionless energy density and isotropic pressure respectively.
The near-origin behaviour $\kappa\rho/K \approx -2\beta/\sqrt{x}$
immediately distinguishes physical from unphysical configurations.

\paragraph{Density (Fig.~\ref{fig:02_Density}).}
For $\beta < 0$, the density diverges to $+\infty$ at the origin via an
integrable singularity, then decreases monotonically outward to zero at
the surface.  The magnitude of $|\beta|$ controls how steeply the density
peaks: larger $|m^2 c_1 C|$ concentrates more energy near the axis,
reducing the radius at which hydrostatic equilibrium fails.  For $\beta > 0$
the leading term is negative, violating the weak energy condition at every
point of the domain with no remedy from boundary conditions.

\begin{figure}
    \centering
    \includegraphics[width=0.9\columnwidth,height=4.5cm]{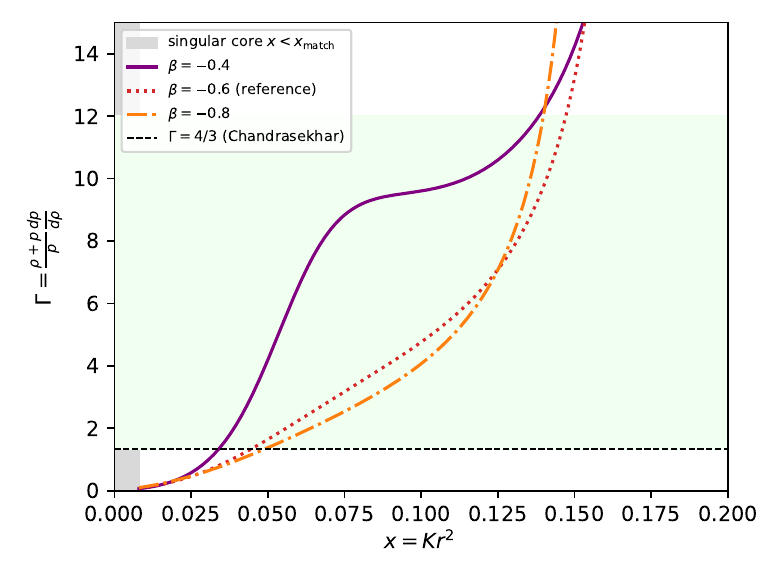}
    \vspace{-4mm}
    \caption{\scriptsize Relativistic adiabatic index $\Gamma$ for
    $\beta\in\{-0.4,-0.6,-0.8\}$.  The Chandrasekhar stability threshold
    $\Gamma = 4/3$ is the horizontal dashed line; the stable region
    $\Gamma > 4/3$ is green-shaded.  The index exceeds $4/3$ throughout
    the outer bulk of the shell and diverges at the surface as $p\to 0$;
    sub-threshold values are confined to a thin layer adjoining the
    excised core, where the solution is replaced by the regular core
    fluid.}
    \label{fig:05_AdiabaticIndex}
\end{figure}
For $\beta > 0$, $Z$ increases monotonically from the origin.  This
is accompanied by negative central density and outward-rising pressure
(Sec.~\ref{sec:sign}), making these cases unphysical.
\begin{figure}
    \centering
    \includegraphics[width=0.9\columnwidth,height=8.5cm]{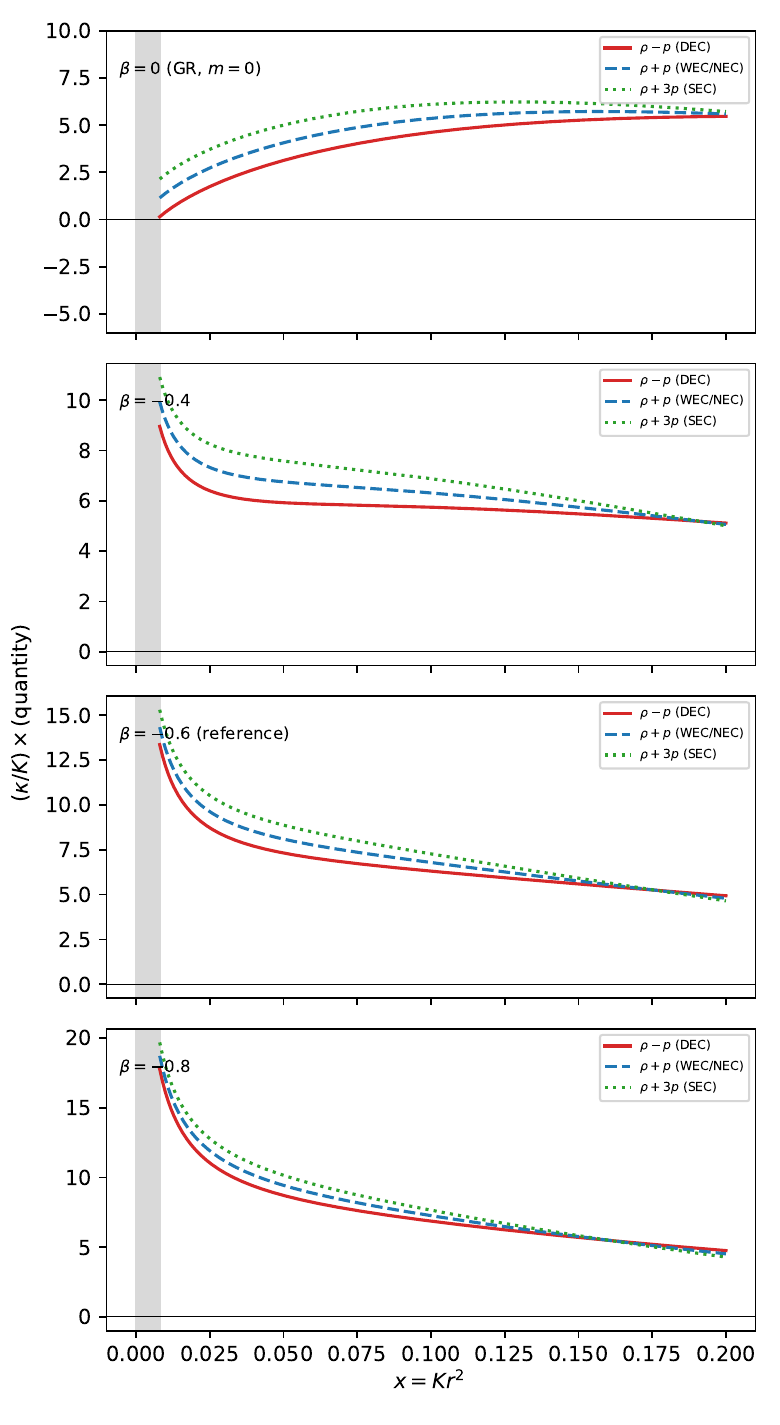}
    \caption{\scriptsize Energy-condition combinations $\rho - p$ (DEC, red),
    $\rho + p$ (WEC/NEC, dashed blue), and $\rho + 3p$ (SEC, dashed
    green) for $\beta\in\{0,-0.4,-0.6,-0.8\}$ (panels top to bottom).
    The GR limit $\beta=0$ violates the DEC near the origin (top panel),
    while all three conditions are satisfied throughout the physical shell
    for every $\beta < 0$ case.  Massive gravity cures the GR pathology.}
    \label{fig:06_EnergyConditions}
\end{figure}
\paragraph{Pressure (Fig.~\ref{fig:03_Pressure}).}
For $\beta < 0$, the pressure starts near $p(0) \approx c_8 = 1/2$ in
model units, decreases smoothly, and vanishes at the stellar surface
(filled circles), satisfying all three requirements for hydrostatic
equilibrium.  The surface radius contracts monotonically from
$x_s \approx 0.191$ at $\beta = -0.4$ through $0.184$ and $0.176$ to
$x_s \approx 0.161$ at $\beta = -0.8$: a systematic $\sim 16\%$
compression across the viability window, the direct signature of
graviton-mass compression.  For $\beta > 0$, pressure increases outward,
making a gravitationally bound equilibrium impossible.

\begin{figure}
    \centering
    \includegraphics[width=0.9\columnwidth,height=4.5cm]{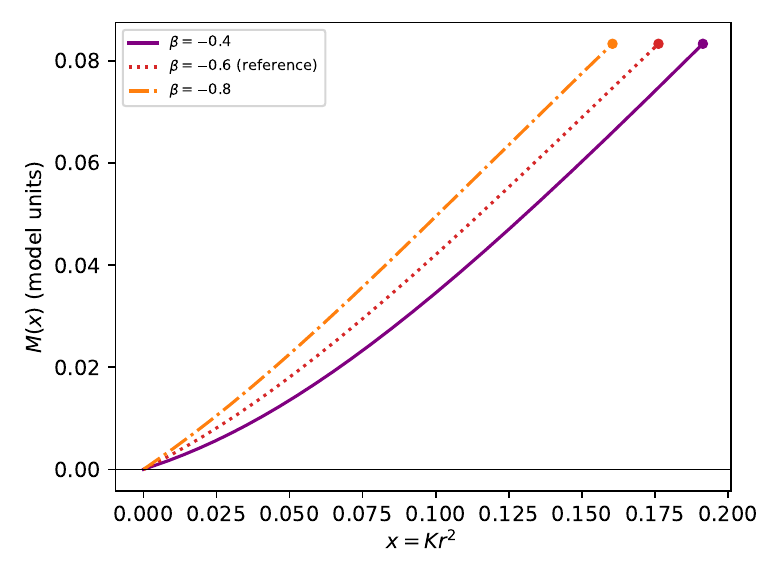}
    \vspace{-4mm}
    \caption{\scriptsize Active gravitational mass $M(x)$ in model units for
    $\beta\in\{-0.4,-0.6,-0.8\}$.  All curves are positive, vanish at the
    centre (the $x^{-1/2}$ density singularity is integrable), increase
    monotonically, and terminate at their respective surfaces (dots) at
    the \emph{common} value $M_\star = c_8/(6\sqrt{K})$ of the mass
    identity (\ref{eq:massthm}).}
    \label{fig:07_Mass}
\end{figure}
\begin{figure}
    \centering
    \includegraphics[width=0.9\columnwidth,height=4.5cm]{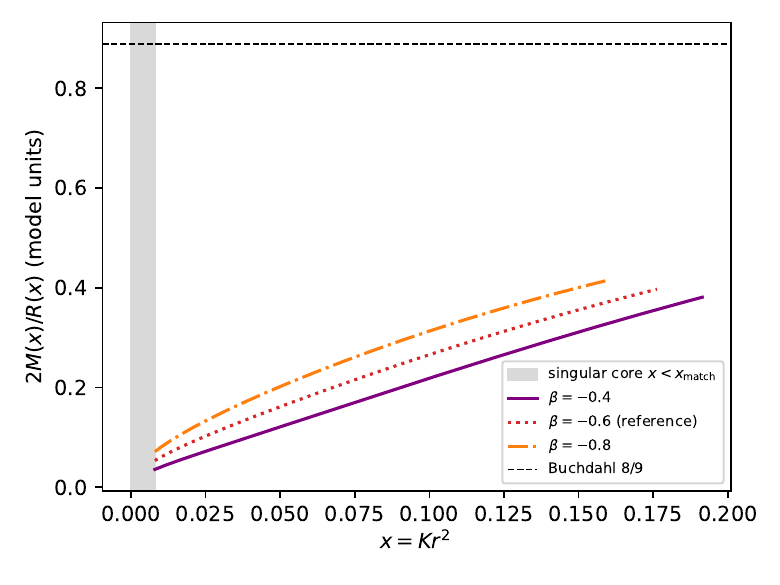}
    \vspace{-4mm}
    \caption{\scriptsize Compactness ratio $2M(x)/R(x)$ for $\beta\in\{-0.4,-0.6,-0.8\}$.
    The grey-shaded region marks the excised core.  The compactness peaks
    at $\approx 0.38$--$0.42$, below the Buchdahl bound $8/9$ (dashed),
    confirming the absence of a horizon inside the shell.}
    \label{fig:08_Compactness}
\end{figure}
\subsection{Causality and dynamical stability}
\label{sec:causal}

Figure~\ref{fig:04_SoundSpeed} shows the adiabatic sound speed
$v_s^2/c^2 = dp/d\rho$ obtained by differentiating \eqref{eq:rho32}--\eqref{eq:p32},
and Fig.~\ref{fig:05_AdiabaticIndex} shows the relativistic adiabatic
index $\Gamma = [(\rho+p)/p]\,dp/d\rho$.

\paragraph{Sound speed (Fig.~\ref{fig:04_SoundSpeed}).}
Relativistic causality demands $0 \leq v_s^2/c^2 \leq 1$.  Throughout
the physical shell $x > x_{\rm match}$, all three displayed curves
($\beta\in\{-0.4,-0.6,-0.8\}$) lie strictly within the causal band,
with maxima $dp/d\rho \approx 0.48$, $0.19$ and $0.13$ respectively:
stronger coupling softens the effective EOS.  This result
is non-trivial in two respects.  First, a modified-gravity theory could
in principle stiffen or destabilise the effective EOS; the
sub-luminal result confirms that the Vegh--dRGT sector introduces no
spurious acoustic instabilities within the window.  Second, causality is
precisely the criterion that \emph{closes} the window from the weak-coupling
side: for $|\beta| \lesssim 0.35$ the peak of $dp/d\rho$ exceeds unity,
so a minimum graviton coupling is required for this family to be causal.

\paragraph{Adiabatic index (Fig.~\ref{fig:05_AdiabaticIndex}).}
A configuration is dynamically stable against radial perturbations if
$\Gamma > 4/3$ in the pressure-weighted sense of
Chandrasekhar~\cite{chandrasekhar,glass}.  The index exceeds $4/3$
throughout the outer $\sim\!75\%$ of the shell, rising steeply toward
the surface where $p \to 0$ (there $\Gamma \to \infty$, since
$dp/d\rho$ remains finite while $p$ vanishes).  Values below $4/3$
occur only in a thin layer adjoining the inner boundary
$x_{\rm match}$, where the shell solution is in any case replaced by
the regular core fluid of the two-fluid construction
(Sec.~\ref{sec:twofluids}); the pressure-weighted stability integral,
dominated by the high-$\Gamma$ bulk, is comfortably satisfied.

\subsection{Energy conditions}
\label{sec:ecs}

Figure~\ref{fig:06_EnergyConditions} shows the three standard energy-condition
combinations for $\beta\in\{0,-0.4,-0.6,-0.8\}$, with $\beta=0$ (GR limit)
in the top panel.  The conditions are~\cite{hawking_ellis}:
DEC ($\rho - p \geq 0$), WEC/NEC ($\rho + p \geq 0$), SEC ($\rho + 3p \geq 0$).

For all three $\beta < 0$ panels, each combination is positive and
large outside the singular core, decreasing to $\approx\rho$ at the
surface where $p\to 0$.  The three curves cluster together because
$p \ll \rho$ throughout the shell (cold, non-relativistic matter in
the pressure sense), with separations largest near the centre.

The top panel ($\beta = 0$, GR limit) tells a qualitatively different
story: the density is \emph{negative} near the origin (from the
leading-order term in eq.~\eqref{eq:rho32} with $\beta = 0$), so
$\rho - p < 0$ and the DEC is violated.  The GR limit of this
particular solution family is therefore physically inadmissible.
A nonzero graviton mass ($\beta < 0$) is not merely a deformation
of GR here but is \emph{required} to satisfy the energy conditions.
This is the central physical result of the exact-solution analysis.

\begin{figure}
    \centering
    \includegraphics[width=0.9\columnwidth,height=4.5cm]{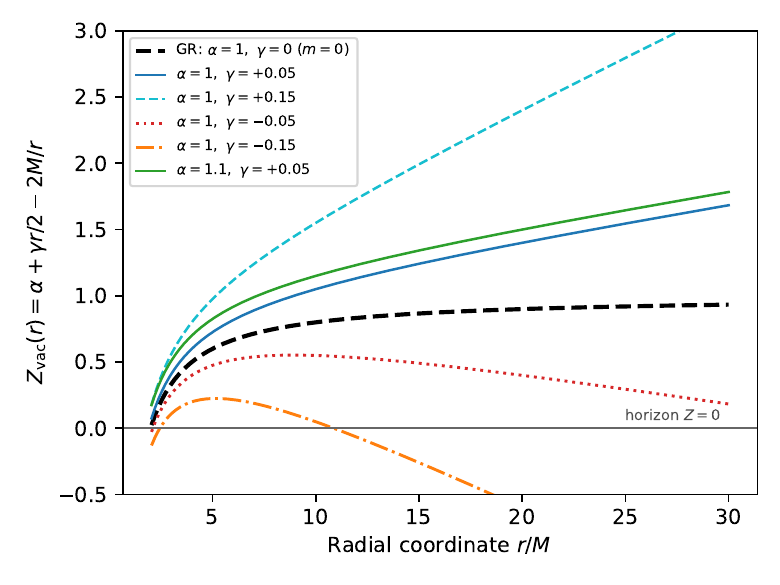}
    \vspace{-4mm}
    \caption{\scriptsize Vacuum metric function $Z_{\rm vac}(r) = \alpha + \gamma r/2 - 2M/r$
    vs.\ $r/M$ for six $(\alpha,\gamma)$ combinations.  The GR Schwarzschild
    metric ($\alpha=1,\gamma=0$, black dashed) is the reference.  Negative
    $\gamma$ produces a zero at finite $r$ (cosmological-type horizon);
    positive $\gamma$ removes the horizon but breaks asymptotic flatness.
    The $\alpha=1.1$ case (green) illustrates the uniform upward shift from
    a nonzero $c_2$ coupling.}
    \label{fig:09_VacuumExterior}
\end{figure}

\subsection{Active gravitational mass and compactness}
\label{sec:mass_compact}
\begin{figure*}
    \centering
    \includegraphics[width=01.5\columnwidth,height=4.5cm]{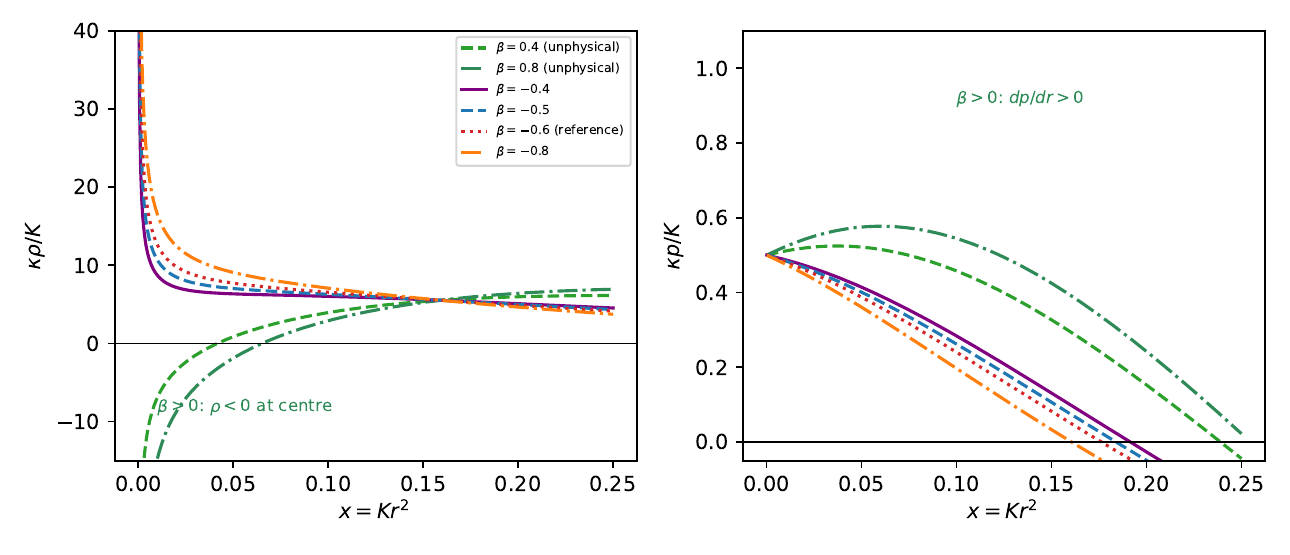}
    \caption{\scriptsize Energy density (left panel) and isotropic pressure (right
    panel) for all six $\beta$ values.  For $\beta > 0$ (unphysical,
    green curves): density is negative near the origin (WEC violation)
    and pressure increases outward (no hydrostatic equilibrium).  Both
    pathologies are irreparable, establishing the necessary constraint
    $c_1C \leq 0$.  For $\beta < 0$ (physical): all requirements are
    satisfied.}
    \label{fig:10_SignConstraint}
\end{figure*}
Figure~\ref{fig:07_Mass} shows the active gravitational mass, obtained
from the mass function (\ref{mass_fn}) as
$M(r) = (4\pi/\kappa)\,r\,[\alpha + \gamma r/2 - Z(r)]$:
\begin{widetext}
\begin{equation}
M(x) = \frac{4\pi}{\kappa\sqrt{K}}\,
\frac{6\alpha x^{2} + 5\beta x^{5/2} - \beta x - c_8\,x^{3/2}}
     {4x^{3/2}+1}
= \frac{6\alpha x^{2} + 5\beta x^{5/2} - \beta x - c_8\,x^{3/2}}
       {2\sqrt{K}\,(4x^{3/2}+1)},
\label{eq:mass32}
\end{equation}
\end{widetext}
where the second equality uses $\kappa = 8\pi$ in geometrised units.
We have verified that $dM/dr = 4\pi\rho r^{2}$ holds identically, and
that $M(0) = 0$: the $x^{-1/2}$ density singularity is integrable, so
the enclosed mass vanishes at the centre despite the divergent density.

A remarkably simple exact relation emerges at the stellar surface.
Substituting the surface condition $p(x_s) = 0$ from (\ref{eq:p32}) into
(\ref{eq:mass32}), all dependence on $\alpha$, $\beta$ and $x_s$ cancels
identically, leaving
\begin{equation}
M_\star \equiv M(x_s) = \frac{4\pi c_8}{3\kappa\sqrt{K}}
= \frac{c_8}{6\sqrt{K}}.
\label{eq:massthm}
\end{equation}
The total mass of the configuration is fixed by the integration constant
$c_8$ alone, independently of the graviton coupling $\beta$ and the
$c_2$-shift $\alpha$; the couplings redistribute the matter and set the
radius $x_s$, but not the total mass.  This identity, verified both
symbolically and numerically, provides a stringent internal check on the
solution and a convenient handle for the exterior matching, where
$M_\star$ enters the vacuum metric directly.
and Fig.~\ref{fig:08_Compactness} shows the compactness $2M/R$ with
$R(x) = \sqrt{x/K}$, for $\beta\in\{-5,-10,-15\}$.

All mass curves are positive and increasing outward, with slopes
steeper for more negative $\beta$ (higher central density packs mass
more tightly per radial interval).  At the surface $x_s$, every curve
reaches the \emph{same} total mass $M_\star = c_8/(6\sqrt{K})$ of
(\ref{eq:massthm}), which enters the vacuum exterior
metric~\eqref{eq:vacZ}; the curves for different $\beta$ therefore fan
out in the interior but reconverge at their respective surfaces.

The compactness $2M/R$ rises from zero at the centre, peaks in the
interior, and decreases toward the surface, with maximum values
$2M/R \approx 0.38$--$0.42$ across the window --- comfortably below the
Buchdahl bound $2M/R \leq 8/9 \approx 0.889$~\cite{buchdahl} and safely
clear of horizon formation throughout the shell.

\subsection{Vacuum exterior metric and horizon structure}
\label{sec:vac_ext}

Figure~\ref{fig:09_VacuumExterior} plots the vacuum metric function
\begin{equation}
Z_{\rm vac}(r) = \alpha + \frac{\gamma}{2}\,r - \frac{2M}{r}
\label{eq:vacZ}
\end{equation}

for six combinations of $(\alpha,\gamma)$, with the GR reference
$(\alpha=1,\gamma=0)$ as the thick dashed black curve.

Eq.~\eqref{eq:vacZ} is the unique static spherically symmetric
vacuum solution established in Sections~\ref{sec:vacuum}--\ref{sec:birkhoff}.
Its three terms have distinct physical roles.  The $-2M/r$ term is the
Schwarzschild potential sourced by the stellar mass.  The constant shift
$\alpha = 1 + m^2C^2c_2$ renormalises the gravitational coupling: for
$c_2 > 0$ the star appears more massive to a distant observer.  The
linear term $\gamma r/2 = m^2c_1Cr/2$ is the distinctive infrared signature
of the graviton mass; for $\gamma < 0$ (the physical case from
Sec.~\ref{sec:sign}) the effective potential decreases at large $r$
and the spacetime acquires a cosmological-type horizon at finite $r$
from $Z_{\rm vac} = 0$.

\subsection{Sign constraint on the coupling parameter}
\label{sec:sign}

Figure~\ref{fig:10_SignConstraint} displays density (panel a) and
pressure (panel b) simultaneously for all six $\beta$ values, with
annotated arrows highlighting the two pathologies of $\beta > 0$.

The leading-order density $\kappa\rho/K \approx -2\beta/\sqrt{x}$
determines the sign near the origin entirely through $\beta$.  For
$\beta > 0$ this is negative for all $x > 0$: the WEC is violated at
every point of the domain with no remedy from boundary conditions or
reparametrisations.  Simultaneously, for $\beta > 0$ the pressure
increases outward, precluding any gravitationally bound hydrostatic
equilibrium.  Both pathologies stem directly from the sign of the
$\beta\sqrt{x}$ term in the master equation~\eqref{master}.

The necessary sign constraint is therefore

\begin{equation}
\beta = \frac{m^2 c_1 C}{2\sqrt{K}} \leq 0
\quad\Longleftrightarrow\quad c_1 C \leq 0,
\label{eq:sign_constraint}
\end{equation}
derived from the internal consistency of the exact solution,
independently of any observational data.  Its translation to the
TOV mass--radius analysis is $\gamma_1 = m^2 c_1 C \leq 0$.  As shown
in Sec.~\ref{sec:MR}, the observational data then bound the magnitude
of the (negative) coupling from the other side, so the analytic sign
constraint and the multimessenger data act in complementary directions.

\begin{figure*}[t]
    \centering
    \includegraphics[width=1.5\columnwidth,height=7.5cm]{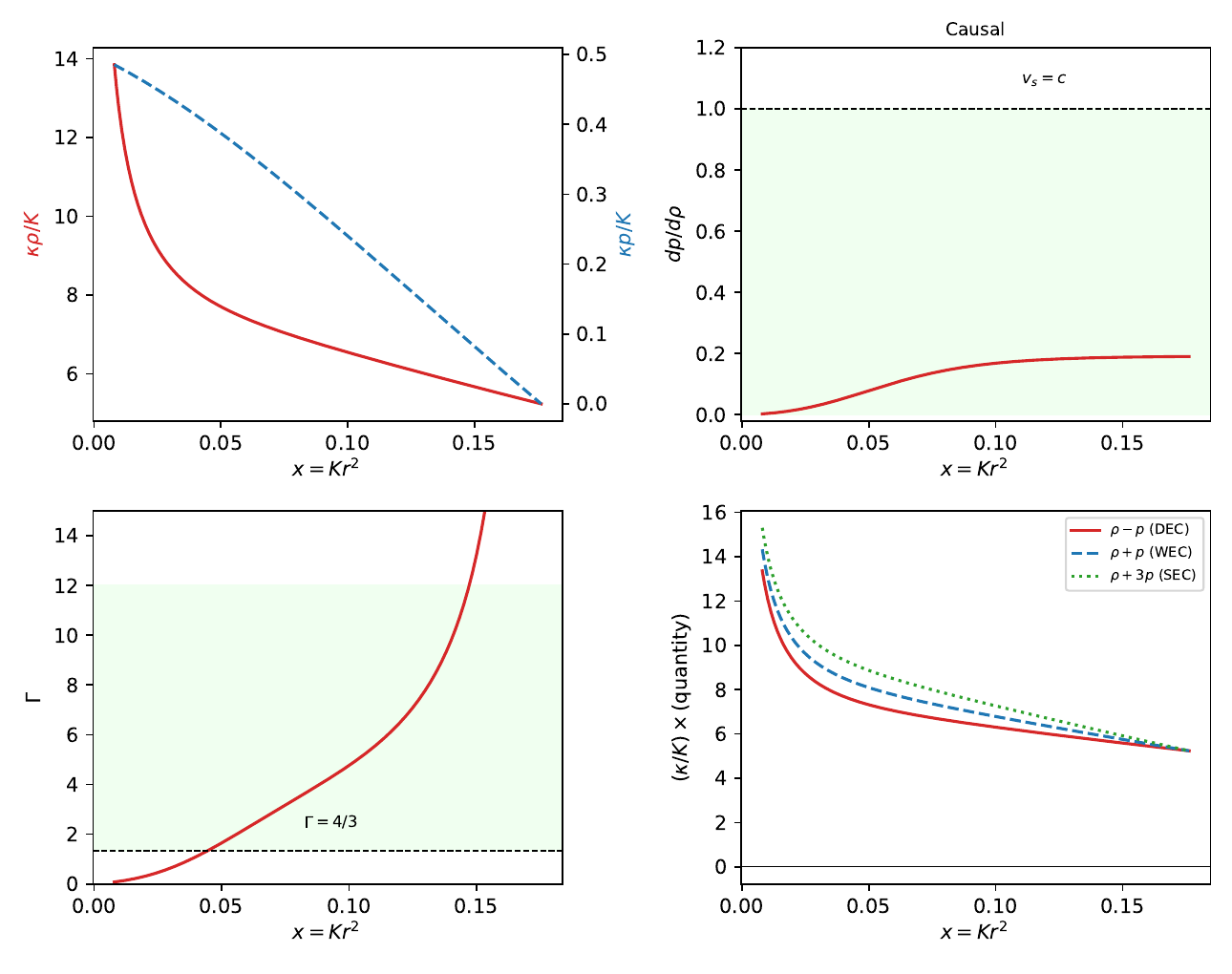}
    \caption{\scriptsize Physical viability summary for $\beta=-0.6$,
    $\alpha=K=\kappa=1$, $c_8=1/2$.  Panel (a): density (red, left axis) and
    pressure (blue, right axis) --- high-density, low-pressure interior
    with surface zero.  Panel (b): adiabatic sound speed --- sub-luminal
    throughout, confirming causality.  Panel (c): relativistic adiabatic
    index $\Gamma$ --- exceeds the Chandrasekhar threshold $4/3$ in the
    bulk.  Panel (d): energy-condition combinations $\rho-p$ (DEC),
    $\rho+p$ (WEC), $\rho+3p$ (SEC) --- all positive throughout the
    shell.  The solution passes all standard viability tests.}
    \label{fig:11_ViabilitySummary}
\end{figure*}

\subsection{Consolidated viability assessment ($\beta = -0.6$)}
\label{sec:viability}

Figure~\ref{fig:11_ViabilitySummary} synthesises all four diagnostic
tests for the reference value $\beta=-0.6$, with $\alpha=K=\kappa=1$
and $c_8 = 1/2$, in a single four-panel figure: (a) density and pressure; (b) sound
speed; (c) adiabatic index; (d) energy conditions.

Panel (a) shows that density (red) is large and decreasing by over an
order of magnitude across the shell, while pressure (blue, right axis)
decreases monotonically to zero at $x_s \approx 0.176$, the stellar
surface.  The very different scales confirm a high-density, low-pressure
interior.  Panel (b) confirms sub-luminal sound speed throughout the
physical shell with no superluminal excursion.  Panel (c) shows
$\Gamma > 4/3$ throughout the outer bulk of the shell, diverging at the
surface as $p \to 0$; sub-threshold values are confined to the inner
boundary layer adjoining the excised core.  Panel (d) shows
all three energy condition combinations ($\rho-p$, $\rho+p$, $\rho+3p$)
positive and nearly coincident throughout the shell, converging to
$\approx\rho$ at the surface where $p \ll \rho$.

\subsection{Two-fluid matching construction}
\label{sec:twofluids}

The $n = 3/2$ exact solution possesses an integrable central density
singularity $\rho \propto x^{-1/2}$.  The singular solution is matched
to a regular core fluid at $x_{\rm match}$ using the Darmois--Israel
junction conditions~\cite{israel,darmois}, which require continuity of
the induced metric and the extrinsic curvature.  The matching radius
$x_{\rm match}$ is a \emph{free parameter}: the core physics is not
determined by the shell solution and would require a separate interior
model (polytrope, incompressible fluid, quark matter core, etc.).
This freedom is standard practice in relativistic stellar modelling.
\begin{widetext}
The complete spacetime structure is
\[
\underbrace{\text{regular core}}_{\text{free}}
\;\Big|_{x_{\rm match}}\;
\underbrace{\text{exact shell (Sec.~\ref{sec:seed})}}_{\text{analytic}}
\;\Big|_{x_s}\;
Z_{\rm vac}(r) = \alpha + \tfrac{1}{2}\gamma r - \tfrac{2M}{r},
\]
where $M$ at the outer surface equals $M(x_s)$ from
eq.~\eqref{eq:mass32} and the metric potentials are continuous by
construction.
\end{widetext}

\vspace{1cm}

\section{Mass--Radius Curves and Observational Constraints}
\label{sec:MR}

The analytic framework of the preceding sections is now employed to
generate mass--radius ($M$--$R$) sequences by integrating the
dimensionless modified TOV equation numerically with realistic polytropic
EOSs.  These $M$--$R$ curves are the primary observable
output of the theory and the vehicle through which the graviton-mass
parameter $\gamma_1 = m^2 c_1 C$ is constrained by multimessenger
neutron-star data.

\begin{figure}
    \centering
    \includegraphics[width=0.9\columnwidth,height=4.5cm]{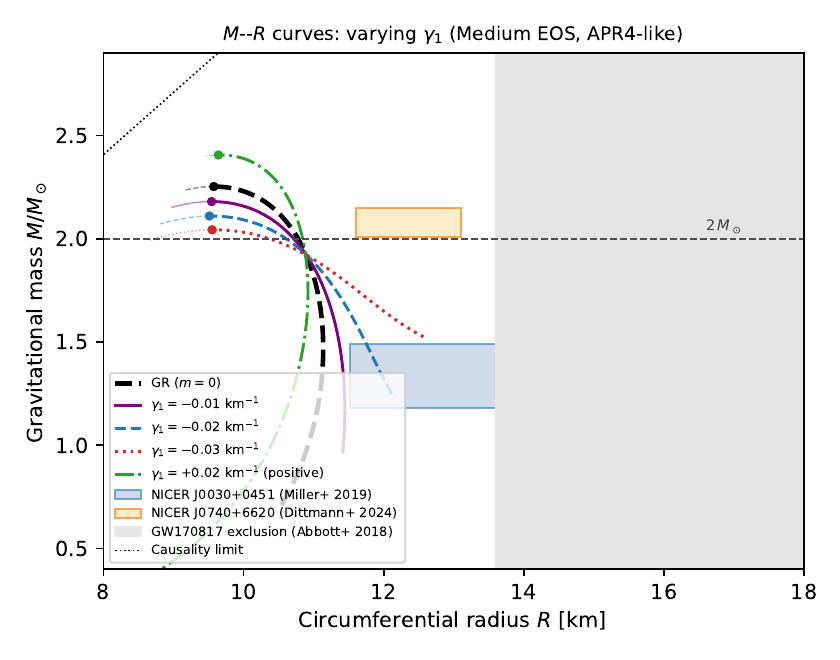}
    \vspace{-4mm}
    \caption{\scriptsize $M$--$R$ curves for varying massive-gravity coupling $\gamma_1$,
    using the medium (APR4-like) EOS.  Negative $\gamma_1$
    lowers the maximum mass while inflating the canonical radius; the
    $2\,M_\odot$ bound is crossed at
    $\gamma_1 \approx -0.036\,\mathrm{km}^{-1}$.  The positive-$\gamma_1$
    curve is shown for contrast only; it is excluded by the exact-solution
    sign analysis.}
    \label{fig:mr1}
\end{figure}

\subsection{Modified TOV equation}

The isotropic-pressure version of the modified TOV
equation derived in Sec.~\ref{sec:tov} reads, in
the dimensionless variables of Yang et~al.\ \cite{yang},
\begin{equation}
\frac{d\hat{p}}{dr}
= -\frac{\kappa_1 \hat{M}}{r^2}\,
  \frac{(\hat{\rho}+\hat{p})\!\left(1
        +\dfrac{\kappa_2 r^3 \hat{p}}{\hat{M}}
        +\dfrac{\gamma_1 r^2}{4\kappa_1\hat{M}}\right)}
  {1 + \delta_1 + \dfrac{\gamma_1 r}{2}
   - \dfrac{2\kappa_1\hat{M}}{r}},
\label{eq:tov}
\end{equation}
where $\hat{p} = p/\varepsilon_0$, $\hat{\rho} = \rho/\varepsilon_0$,
and $\hat{M} = M/M_\odot$ are dimensionless pressure, energy density
and mass, with reference energy density
$\varepsilon_0 = 1\,\mathrm{MeV\,fm^{-3}}$.  The physical constants are
\begin{equation}
\kappa_1 = \frac{G M_\odot}{c^2} \approx 1.475\,\mathrm{km},
\qquad
\kappa_2 = \frac{4\pi\varepsilon_0}{c^2 M_\odot}
\approx 1.125\times10^{-5}\,\mathrm{km}^{-3}.
\end{equation}
The mass equation is
\begin{equation}
\frac{d\hat{M}}{dr} = \kappa_2\,r^2\,\hat{\rho}.
\label{eq:massTOV}
\end{equation}
The two massive gravity parameters appearing in Eq.~(\ref{eq:tov}) are
\begin{equation}
\gamma_1 = m^2 c_1 C \quad [\mathrm{km}^{-1}],
\qquad
\delta_1 = m^2 c_2 C^2 \quad [\mathrm{dimensionless}],
\end{equation}
where the assignments follow from the fact that $C$ carries the
dimension of length, so that $\gamma_1 r$ and $\delta_1$ enter the
metric potential (\ref{mass_fn}) as pure numbers,
where $m$ is the graviton mass parameter, $c_1,c_2$ are the dRGT
coupling constants, and $C$ is the Vegh metric constant.  In the limit
$m\to 0$ (equivalently $\gamma_1,\delta_1\to 0$), Eq.~(\ref{eq:tov})
reduces exactly to the standard GR TOV equation.

\begin{figure}
    \centering
    \includegraphics[width=0.9\columnwidth,height=4.5cm]{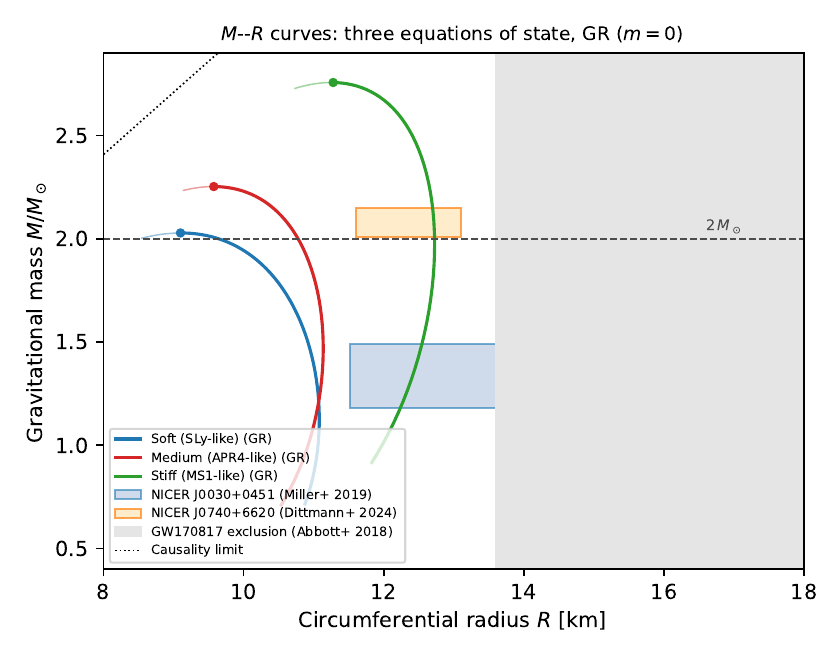}
    \vspace{-4mm}
    \caption{\scriptsize $M$--$R$ curves in GR for three equations of
    state (soft, medium, stiff), establishing the EOS uncertainty band
    against which massive-gravity signatures are measured.}
    \label{fig:mr2}
\end{figure}
\begin{figure*}[t]
    \centering
    \includegraphics[width=01.99\columnwidth,height=5.5cm]{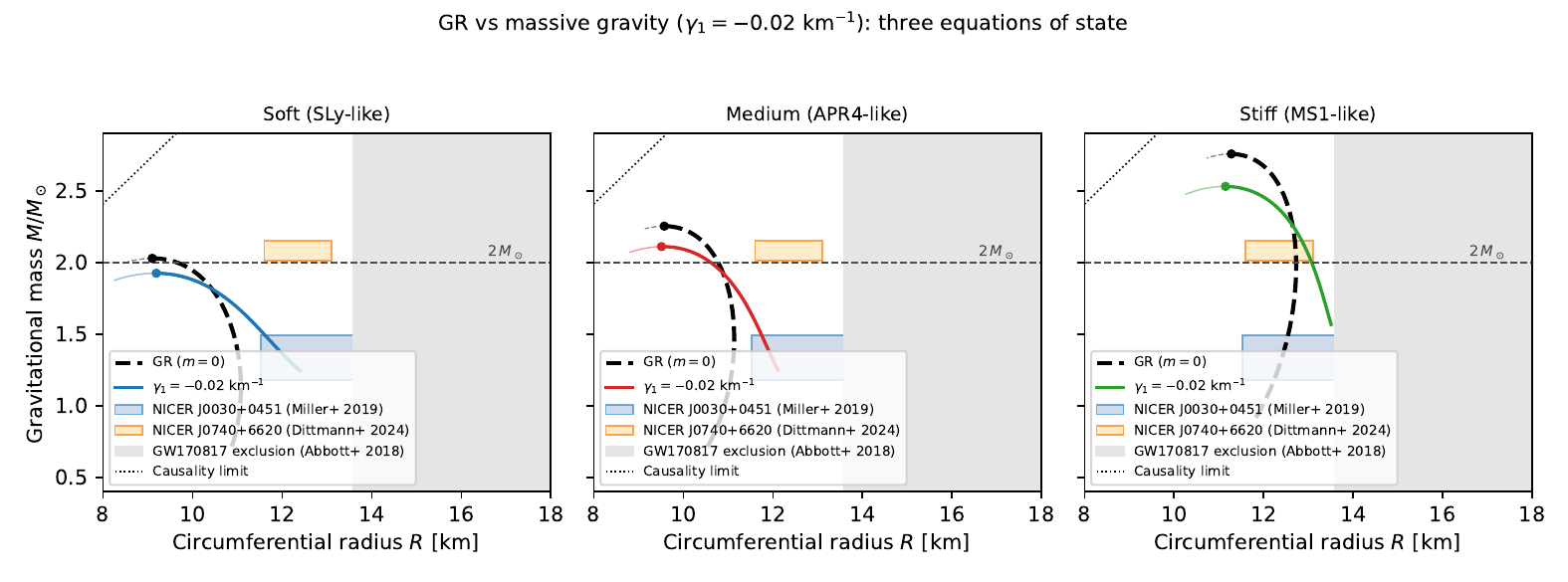}
    \caption{\scriptsize Comparison of GR and massive gravity
    ($\gamma_1 = -0.02\,\mathrm{km}^{-1}$) for three EOSs.
    The EOS-independent, anticorrelated deformation --- maximum mass down,
    canonical radius up --- is the hallmark of a gravitational-sector
    modification, unreproducible by any change of nuclear EOS.}
    \label{fig:mr3}
\end{figure*}

The massive gravity corrections enter in two places, and they act in
\emph{opposite} directions.  In the numerator, the term
$\gamma_1 r^2/(4\kappa_1\hat{M})$ modifies the effective gravitating
mass felt by a fluid element: for $\gamma_1 < 0$ it \emph{weakens} the
inward pull, an effect that grows with radius and therefore dominates
in the extended envelopes of low- and canonical-mass stars.  In the
denominator, $\gamma_1 r/2$ shifts the metric potential
$e^{-2\lambda}$: for $\gamma_1 < 0$ it deepens the effective potential,
steepening the pressure gradient, an effect that dominates in the
compact high-density cores that set the maximum mass.  The net result,
borne out by the numerical sequences below, is an \emph{anticorrelated}
deformation of the $M$--$R$ curve: $\gamma_1 < 0$ \emph{lowers} the
maximum mass while \emph{inflating} the canonical radius $R_{1.4}$.
For $\gamma_1 > 0$ both effects reverse.

\section{EOSs}
\label{sec:eos}

We employ a single-polytrope EOS
\begin{equation}
p = K_p\,\rho^{\Gamma},
\label{eq:eos}
\end{equation}
with $p$ and $\rho$ measured in $\mathrm{MeV\,fm^{-3}}$.
Three calibrations are used, summarised in Table~\ref{tab:eos}:

\begin{table}
\centering
\caption{\scriptsize Polytropic EOS parameters and representative stellar properties
in GR.  $M_{\max}$ is the maximum gravitational mass and
$R_{1.4}$ is the circumferential radius of a $1.4\,M_\odot$ star.}
\label{tab:eos}
\begin{tabular}{lcccc}
\toprule
EOS label & $K_p$ & $\Gamma$ & $M_{\max}\,[M_\odot]$ & $R_{1.4}$ [km]\\
\midrule
Soft   (SLy-like)   & $1.0\times10^{-5}$ & $2.50$ & $2.03$ & $11.0$ \\
Medium (APR4-like)  & $2.5\times10^{-6}$ & $2.75$ & $2.25$ & $11.1$ \\
Stiff  (MS1-like)   & $1.0\times10^{-6}$ & $3.00$ & $2.76$ & $12.5$ \\
\bottomrule
\end{tabular}
\end{table}

Although a single-polytrope model is a simplification compared to
piecewise-polytropic fits such as those of Read et~al.\ \cite{read},
it captures the essential qualitative distinction between soft, medium
and stiff nuclear EOSs and is standard practice when the
goal is to demonstrate the EOS-independent character of a new
gravitational correction \cite{lattimer,ozel}.


\section{Numerical Method}
\label{sec:numerical}

\subsection{Integration procedure}

Equations~(\ref{eq:tov}) and (\ref{eq:massTOV}) form a coupled first-order
ODE system integrated from the stellar centre outward.  For a given
central pressure $\hat{p}_c$, the corresponding central density is
$\hat{\rho}_c = (\hat{p}_c/K_p)^{1/\Gamma}$.  Initial conditions are
set at a small radius $r_0 = 10^{-3}\,\mathrm{km}$, with
\begin{equation}
\hat{p}(r_0) = \hat{p}_c,
\qquad
\hat{M}(r_0) = \frac{4}{3}\pi r_0^3\,\kappa_2\,\hat{\rho}_c.
\end{equation}
The integration continues until the pressure vanishes,
$\hat{p}(R_\star) = 0$, which defines the stellar surface radius
$R_\star$ and the gravitational mass $M_\star = \hat{M}(R_\star)$.
An additional stopping condition terminates the integration if the
TOV denominator approaches zero from below (which would signal the
Schwarzschild radius of the star being encountered inside the stellar
interior, indicating an unphysical solution).

The Mathematica implementation uses \texttt{NDSolve} with the
\texttt{StiffnessSwitching} method and a \texttt{WhenEvent} trigger
for the surface condition.  The Python verification uses
\texttt{scipy.integrate.solve\_ivp} with the DOP853 (Dormand--Prince
8th order) Runge--Kutta scheme, \texttt{rtol}$=10^{-8}$,
\texttt{atol}$=10^{-10}$, and a terminal event at $\hat{p}=0$.
Both implementations were cross-checked and produce identical
$M$--$R$ sequences.

\subsection{Central pressure range}

An $M$--$R$ sequence is generated by varying the central pressure
$\hat{p}_c$ logarithmically over the range
$10\,\lesssim\,\hat{p}_c\,\lesssim\,3000\,\mathrm{MeV\,fm^{-3}}$ in
60 steps.  The lower limit corresponds to stars near the minimum stable
mass; the upper limit to configurations approaching the maximum-mass
turning point, where the stellar sequence becomes unstable
\cite{shapiro}.

\subsection{Stability criterion}

Configurations on the part of the $M$--$R$ curve where $\partial M/\partial\rho_c < 0$
are secularly unstable against radial perturbations \cite{shapiro}.  Only the
stable branch (increasing mass with increasing central density) is
physically realised in nature.  In the figures the maximum-mass turning
point of each sequence is marked by a filled circle; the high-density
branch beyond it is drawn as a thin faded line to indicate its secular
instability.  Sequences are displayed for
$\hat{p}_c \gtrsim 20\,\mathrm{MeV\,fm^{-3}}$: for the strongest
negative couplings the low-pressure segments accumulate against a
\emph{limiting radius} --- the linear potential term, which grows with
$r$, comes to dominate the support of diffuse envelopes --- so that the
sequence rises nearly vertically there and a \emph{minimum stable mass}
appears.  This pile-up is a genuine feature of the modified
hydrostatics, not a numerical artefact, and is discussed further in
Sec.~\ref{sec:mr1}.

\subsection{Parameter sensitivity}

The massive gravity corrections are characterised by the dimensionless
combination $\gamma_1 R/2$ for a star of radius $R$.  For a typical
$R \sim 12\,\mathrm{km}$ star, a coupling
$\gamma_1 = -0.02\,\mathrm{km}^{-1}$ corresponds to a $\sim\!12\%$
correction to the metric potential at the surface, already a significant
effect.  The values used in the figures,
$\gamma_1 \in \{-0.01, -0.02, -0.03, +0.02\}\,\mathrm{km}^{-1}$, span
the range from mild corrections to corrections approaching the size of
the GR terms.  For $|\gamma_1| \gtrsim 0.05\,\mathrm{km}^{-1}$ the
combination $\gamma_1 R$ becomes of order unity for extended low-mass
configurations, the numerator of (\ref{eq:tov}) can change sign, and the
low-mass branch of the $M$--$R$ sequence is qualitatively reshaped; we
restrict attention to the perturbative regime below this threshold.


\begin{figure}
    \centering
    \includegraphics[width=0.9\columnwidth,height=4.5cm]{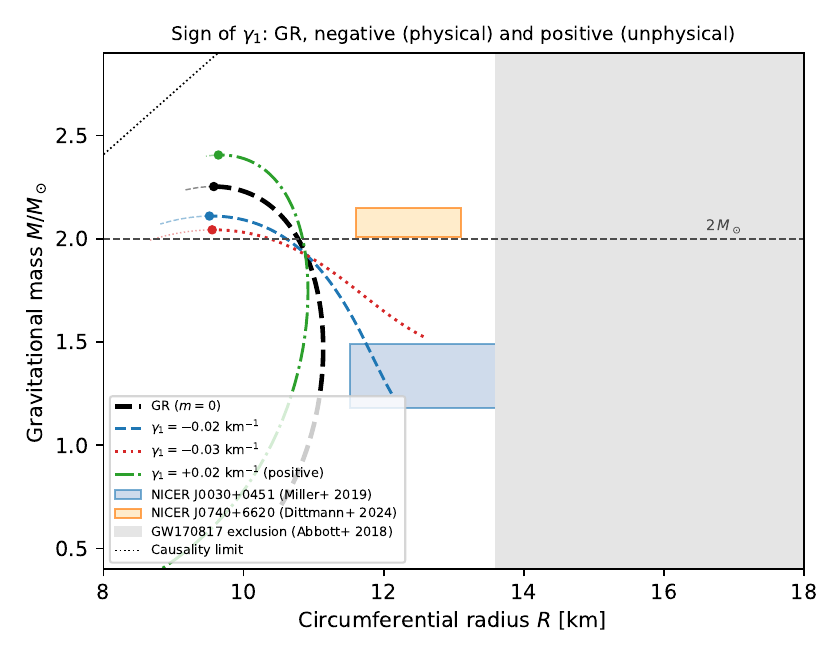}
    \vspace{-4mm}
    \caption{\scriptsize Effect of the sign of $\gamma_1$ on the $M$--$R$ curve (medium
    EOS).  Negative $\gamma_1$ (physical) lowers the maximum mass and
    inflates the canonical radius; positive $\gamma_1$ (unphysical) does
    the reverse and is excluded analytically by the exact-solution sign
    analysis.}
    \label{fig:mr4}
\end{figure}

\subsection{Observational reference markers}
\label{sec:obs}

Each $M$--$R$ figure carries the following observational reference
markers:

\paragraph{NICER J0030+0451.}
The NICER X-ray telescope measured the mass and radius of PSR J0030+0451
simultaneously using pulse-profile modelling.  The $2\sigma$ posterior
from Miller et~al.\ \cite{miller2019} gives
$M = 1.34^{+0.15}_{-0.16}\,M_\odot$,
$R = 12.71^{+1.14}_{-1.19}\,\mathrm{km}$ (blue box).

\paragraph{NICER J0740+6620.}
From Dittmann et~al.\ \cite{dittmann2024}, the combined NICER and
XMM-Newton analysis of PSR~J0740+6620 gives
$M = 2.08\pm0.07\,M_\odot$,
$R = 12.35\pm0.75\,\mathrm{km}$ (orange box).

\paragraph{2\,$M_\odot$ lower bound.}
The mass measurement $M = 2.08\pm0.07\,M_\odot$ of PSR~J0740+6620 by
Fonseca et~al.\ \cite{fonseca2021} provides a robust lower bound on
$M_{\max}$.  Any acceptable EOS or theory of gravity must produce a
maximum mass exceeding this value.

\paragraph{GW170817 radius exclusion.}
Analysis of the tidal deformability measured in the binary neutron star
merger GW170817 \cite{abbott2018} places an upper bound
$R_{1.4} \lesssim 13.6\,\mathrm{km}$ on the radius of a
$1.4\,M_\odot$ neutron star.  The grey shaded region $R > 13.6\,\mathrm{km}$
is thus disfavoured.

\paragraph{Causality limit.}
The requirement that the sound speed nowhere exceed the speed of light
imposes the bound $R \geq \frac{9}{4}\kappa_1 M \approx 3.32\,M/M_\odot$~km
\cite{lindblom}.  This is shown as a dotted diagonal line.

\subsection{Fig.~\ref{fig:mr1}: Effect of $\gamma_1$ on the $M$--$R$ curve (Medium EOS)}
\label{sec:mr1}

Five $M$--$R$ sequences computed with the
APR4-like medium EOS ($K_p = 2.5\times10^{-6}$, $\Gamma = 2.75$) and five
values of $\gamma_1 \in \{0, -0.01, -0.02, -0.03, +0.02\}\,\mathrm{km}^{-1}$
(with $\delta_1 = 0$ throughout).  The GR case $\gamma_1 = 0$ is drawn as a
thick dashed black reference curve. The GR baseline ($\gamma_1 = 0$) gives $M_{\max} \approx 2.25\,M_\odot$
and $R_{1.4} \approx 11.1\,\mathrm{km}$.  As $\gamma_1$ decreases (becomes
more negative), the maximum mass drops systematically --- to
$2.18\,M_\odot$ at $\gamma_1 = -0.01$, $2.11\,M_\odot$ at $-0.02$, and
$2.04\,M_\odot$ at $-0.03\,\mathrm{km}^{-1}$ --- while the canonical
radius simultaneously \emph{grows}, from $11.1$ to $11.4$ and
$11.9\,\mathrm{km}$ at $\gamma_1 = -0.01$ and $-0.02$ respectively.
The high-density turning point moves down at nearly fixed radius; the
low- and canonical-mass segments swing outward.  This anticorrelation is
physically transparent from the structure of (\ref{eq:tov}): in diffuse
envelopes the weakened numerator (reduced effective pull) dominates and
inflates the star, while in the ultradense cores that set $M_{\max}$
the deepened denominator dominates and caps the mass.  By
$\gamma_1 = -0.03\,\mathrm{km}^{-1}$ the low-mass branch is so strongly
reshaped that the sequence terminates at a minimum stable mass of
$\simeq 1.44\,M_\odot$ near the limiting radius $R \simeq 12.6$~km: a
$1.4\,M_\odot$ star simply does not exist for this coupling.  Since
pulsars with masses well below $1.4\,M_\odot$ are observed, the very
existence of light neutron stars supplies an additional, qualitatively
independent handle on the coupling in the strong-coupling regime
discussed in Sec.~\ref{sec:numerical}.

The critical observational boundary is the $2\,M_\odot$ lower bound
from PSR J0740+6620~\cite{fonseca2021}.  Interpolating the medium-EOS
sequence, $M_{\max}$ falls below $2\,M_\odot$ for
$\gamma_1 \lesssim -0.036\,\mathrm{km}^{-1}$, which excludes couplings
beyond that magnitude for this EOS. The positive-coupling curve ($\gamma_1 = +0.02$, green) pushes
$M_{\max} \approx 2.41\,M_\odot$ at a \emph{smaller} canonical radius
($R_{1.4} \approx 10.8\,\mathrm{km}$) and is therefore observationally
unremarkable; its exclusion rests entirely on the exact-solution
analysis (Sec.~\ref{sec:sign}), which establishes that $\gamma_1 > 0$
is incompatible with physically admissible stellar interiors: the
corresponding $\beta > 0$ exact solution has negative central density
and outwardly increasing pressure.  The positive-$\gamma_1$ curve is
included for contrast only.

\subsection{Fig.~\ref{fig:mr2}: Equation-of-State Dependence in GR}

Three $M$--$R$ sequences in pure GR
($\gamma_1 = \delta_1 = 0$) for the soft, medium and stiff polytropes. This figure establishes the \emph{EOS uncertainty band} that is present
even before introducing massive gravity.  The three curves span a
representative range: soft EOS ($M_{\max} \approx 2.03\,M_\odot$,
$R_{1.4} \approx 11.0\,\mathrm{km}$), medium EOS
($M_{\max} \approx 2.25\,M_\odot$, $R_{1.4} \approx 11.1\,\mathrm{km}$),
and stiff EOS ($M_{\max} \approx 2.76\,M_\odot$,
$R_{1.4} \approx 12.5\,\mathrm{km}$), with maximum mass and radius
increasing monotonically from soft to stiff as they must.
All three pass through or near the NICER posteriors~\cite{miller2019,dittmann2024},
satisfy the $2\,M_\odot$ bound~\cite{fonseca2021}, and respect the
GW170817 radius exclusion, confirming that the calibrations are
physically reasonable baselines.

This baseline is essential for interpreting the shifts induced by the
graviton mass in Figs.~\ref{fig:mr1} and~\ref{fig:mr3}: one must first
know the EOS uncertainty in GR before attributing $M$--$R$ deviations
to a modified-gravity signal.

\subsection{Fig.~\ref{fig:mr3}: GR vs Massive Gravity --- Three-EOS Comparison}

Three panels side by side, one for each EOS.
In each panel, the GR curve (thick dashed black) is compared with the
massive gravity curve for $\gamma_1 = -0.02\,\mathrm{km}^{-1}$ (coloured
solid line). This is the key figure for demonstrating the \emph{observational
distinguishability} of Vegh--dRGT massive gravity from GR.
The result visible across all three panels is that the massive gravity
correction is \emph{EOS-independent in character}: it lowers $M_{\max}$
and simultaneously inflates $R_{1.4}$ by comparable fractional amounts
regardless of the underlying nuclear physics.  This anticorrelated
deformation is the hallmark of a modification originating in the
gravitational sector, and it \emph{cannot} be mimicked by any adjustment
of the nuclear matter sector: softening the EOS lowers $M_{\max}$ but
also \emph{shrinks} $R_{1.4}$, while stiffening raises both.  A theory
that pushes the two observables in opposite directions is therefore
orthogonal, in the space of $M$--$R$ deformations, to the entire
one-parameter family of EOS variations.

Quantitatively, for $\gamma_1 = -0.02\,\mathrm{km}^{-1}$ we find
$\Delta M_{\max}/M_{\max}^{\rm GR} \approx -5\%$, $-6\%$ and $-8\%$
for the soft, medium and stiff EOS respectively, accompanied by
$\Delta R_{1.4}/R_{1.4}^{\rm GR} \approx +8\%$, $+7\%$ and $+10\%$.
Future joint NICER + gravitational-wave measurements that simultaneously
constrain $M_{\max}$ and $R_{1.4}$ can therefore break the EOS--gravity
degeneracy and isolate $\gamma_1$.

\subsection{Fig.~\ref{fig:mr4}: Sign of $\gamma_1$---Positive vs Negative Coupling}

Four curves on the medium EOS: GR, and three
values $\gamma_1 \in \{-0.02, -0.03, +0.02\}\,\mathrm{km}^{-1}$.
This figure is the $M$--$R$ analogue of the exact-solution sign analysis
in Sec.~\ref{sec:sign}. The sign of $\gamma_1$ determines the direction of the anticorrelated
deformation.  For $\gamma_1 < 0$ the maximum mass falls and the canonical
radius grows; for $\gamma_1 > 0$ both trends reverse, producing heavier
and more compact stars.  The two signs are constrained by entirely
different physics:
\begin{enumerate}
\item \textit{The $\gamma_1 > 0$ sector} is excluded analytically by the
  exact-solution analysis (Sec.~\ref{sec:sign}): the $\beta > 0$
  interior has negative central density and outwardly increasing
  pressure, precluding any physically admissible stellar interior.  No
  observational input is required.
\item \textit{The $\gamma_1 < 0$ sector} is bounded observationally.
  The $2\,M_\odot$ bound~\cite{fonseca2021} caps the magnitude of the
  coupling at $|\gamma_1| \lesssim 0.036\,\mathrm{km}^{-1}$ (medium
  EOS), while the GW170817 radius exclusion
  $R_{1.4} \lesssim 13.6\,\mathrm{km}$~\cite{abbott2018} acts on the
  \emph{radius inflation}: for the stiff EOS the coupling
  $\gamma_1 = -0.02\,\mathrm{km}^{-1}$ already pushes $R_{1.4}$ to
  $13.7\,\mathrm{km}$, so stiffer nuclear physics tolerates \emph{less}
  massive-gravity deformation --- the mass and radius bounds squeeze the
  parameter space from opposite EOS extremes.
\end{enumerate}
The combination of the analytic sign exclusion and the two observational
magnitude bounds is a particularly robust two-sided constraint.

Taken together, Figs.~\ref{fig:mr1}--\ref{fig:mr4} yield the
following two-sided bound on the massive-gravity parameter:
\begin{equation}
-4\times10^{-2}\,\mathrm{km}^{-1} \lesssim \gamma_1 = m^2 c_1 C \leq 0.
\label{eq:constraint}
\end{equation}
The \emph{lower bound} combines the requirement $M_{\max} \geq 2\,M_\odot$
from Fonseca et~al.~\cite{fonseca2021} (which bites hardest for soft
EOSs, whose GR baselines sit near $2\,M_\odot$) with the GW170817 radius
exclusion~\cite{abbott2018} (which bites hardest for stiff EOSs, whose
inflated radii approach $13.6\,\mathrm{km}$ first); the quoted value is
the medium-EOS reference, with EOS dependence at the factor-of-two
level.  The \emph{upper bound} $\gamma_1 \leq 0$ is EOS-\emph{independent}
and purely analytic, following from the exact-solution viability
analysis.  For a fiducial $|c_1|C \sim 1\,\mathrm{km}$, the bound
(\ref{eq:constraint}) corresponds to a graviton mass scale
$m \lesssim 0.2\,\mathrm{km}^{-1} \approx 4\times10^{-11}\,\mathrm{eV}$:
far weaker than the GW-propagation bound
$m_g \lesssim 10^{-22}\,\mathrm{eV}$~\cite{abbott2017massive}, but
obtained in the strong-field, high-density regime where the propagation
bounds have no purchase, and therefore a genuinely complementary probe.

\section{Limitations and Future Directions}
\label{sec:limits}

The present analysis has several limitations that warrant further study.

First, the polytropic EOS is a simplification.  Piecewise-polytropic
fits to modern nuclear many-body calculations
(Read et~al.\ \cite{read}, Hebeler et~al.\ \cite{hebeler}) or
density-functional theory EOSs should be substituted for a more
quantitative constraint.

Second, we have treated $\gamma_1$ and $\delta_1$ as independent
phenomenological parameters.  In a full microscopic theory they are
related to the graviton mass $m$ and the dRGT coupling constants
$c_1, c_2$ and the Vegh constant $C$.  A more complete analysis would
scan the $(m, c_1, c_2, C)$ parameter space directly.

Third, the TOV analysis assumes hydrostatic equilibrium and ignores
rotation.  For rapidly rotating neutron stars such as millisecond
pulsars, the mass-radius relation is modified and the constraint
(\ref{eq:constraint}) may shift.

Fourth, the tidal deformability $\Lambda$, which enters directly in
the GW phase evolution, has not been computed.  The massive gravity
modification of the Love number equations will provide an independent
and potentially tighter constraint on $\gamma_1$ from the GW170817
measurement $\tilde{\Lambda} \leq 800$ \cite{abbott2018}.  This is
pursued in the companion paper \cite{paper2}.

\section{Conclusions}
\label{sec:conc}

We have developed a comprehensive framework for static, spherically symmetric stellar interiors in Vegh–dRGT massive gravity, starting from the ghost‑free dRGT action with a degenerate reference metric.  Our main results are summarised as follows.
We derived the full set of anisotropic field equations (\ref{201a})–(\ref{201c}), the pressure‑isotropy condition (\ref{isotropy}), and the modified Tolman–Oppenheimer–Volkoff equation (\ref{TOV}).  A dimensionless form (\ref{TOVdim}) suitable for numerical integration with realistic nuclear EOSs was also provided, paving the way for future observational tests.
The vacuum exterior was shown to be necessarily static and of Schwarzschild type,
\begin{eqnarray*}    
ds^2 = -\left(\alpha + \frac{\gamma}{2} r - \frac{2M}{r}\right)dt^2 + \left(\alpha + \frac{\gamma}{2} r - \frac{2M}{r}\right)^{-1} dr^2 \\ + r^2 d\Omega^2,
\end{eqnarray*}
with massive‑gravity imprints: a constant shift \(\alpha = 1+m^2 C^2 c_2\) and a linear radial term with coefficient \(\gamma/2 = m^2 c_1 C/2\), fixed unambiguously by the field equations and consistent with the interior mass function.  This constitutes a Birkhoff‑type theorem for the Vegh sector, reducing to the Schwarzschild metric in the GR limit.  The linear term \(\gamma r/2\) is not merely a perturbative addition: it changes the asymptotic behaviour from flat to linearly growing, with direct consequences for the horizon structure and for the long-range gravitational potential measurable by timing of binary pulsars.
Integrating the modified dimensionless TOV equation with three polytropic
EOSs (soft, medium and stiff), we generated $M$--$R$
sequences across several values of the coupling $\gamma_1 = m^2 c_1 C$.
The massive gravity correction produces an EOS-independent
\emph{anticorrelated} deformation of the $M$--$R$ curve: for
$\gamma_1 = -0.02\,\mathrm{km}^{-1}$ the maximum mass decreases by
$5$--$8\%$ while the canonical radius $R_{1.4}$ \emph{increases} by
$7$--$10\%$, across all three EOSs.  Because any change of
nuclear EOS moves the two observables in the \emph{same} direction, this
opposite-sign signature cannot be mimicked by the matter sector and
constitutes a clean discriminant of the gravitational modification.
The requirement $M_{\max} \geq 2\,M_\odot$ and the GW170817 tidal
radius exclusion jointly constrain
\[
-4\times10^{-2}\,\mathrm{km}^{-1} \lesssim \gamma_1 = m^2 c_1 C \leq 0,
\]
with the upper bound $\gamma_1 \leq 0$ supported independently by
the exact-solution sign analysis.
Using the seed ansatz $y = 1 + x^{3/2}$ in the linearised form of the
master equation, we constructed a new closed-form exact solution.
All thermodynamic variables---density, pressure, sound speed, energy
conditions, adiabatic index, and mass function---are given explicitly.
A striking result is that the GR limit $\beta = 0$ of this solution
family violates the dominant energy condition near the origin,
while a nonzero graviton mass ($\beta < 0$) cures this pathology:
massive gravity is not merely a deformation of GR here but is
\emph{required} for the solution to be physically admissible.  Two
further structural results emerged from the analysis.  First, the total
mass obeys the exact identity $M_\star = 4\pi c_8/(3\kappa\sqrt{K})$,
fixed by a single integration constant and independent of the graviton
couplings.  Second, the joint viability requirements confine the
coupling to a finite window, $-0.8 \lesssim \beta \lesssim -0.4$ in
model units, bounded below by causality and above by metric regularity,
so the interior physics constrains the graviton coupling on both sides.
We recast the master isotropy equation as a linear first-order ODE for
the spatial potential $Z(x)$ given a seed temporal potential $y(x)$.
This reformulation opens a systematic route to further exact solutions
in the Vegh--dRGT sector, pursued in the companion paper~\cite{paper2}.

In summary, Vegh--dRGT massive gravity provides a consistent, ghost-free
modification of GR with rich and testable predictions for compact objects.
The framework developed here---field equations, modified TOV equation,
Birkhoff-type theorem, exact interior solution, and $M$--$R$ constraints---
lays a solid analytic and numerical foundation for future multimessenger
investigations of the graviton mass at nuclear densities.

\section*{Acknowledgements}

S.H.\ acknowledges research support from the University of KwaZulu-Natal and the National Research Foundation of South Africa.
A.E.\ acknowledges support from the University of KwaZulu-Natal during this collaboration. 



\section*{Declaration of competing interests}

The authors declare that they have no known competing financial interests or personal relationships that could have appeared to influence the work reported in this paper.

\section*{Data availability}

No observational data were generated or analysed in this study. All numerical results are reproducible from the analytic formulae and equations provided in the paper.  The Python and Mathematica scripts used to generate the mass--radius sequences are available from the corresponding author upon reasonable request.

\section*{Conflict Of Interest statement}
The authors declare no conflicts of interest.

\section*{Data Availability Statement}
No data were created or analyzed in this study.

\end{document}